\documentclass[aps,pra,10pt,twocolumn,superscriptaddress,longbibliography,nofootinbib]{revtex4-2}

\usepackage{amsmath,amssymb,amsthm,mathtools}
\usepackage{graphicx}
\usepackage{booktabs}
\usepackage{enumitem}
\usepackage{tikz}
\usetikzlibrary{arrows.meta}
\usepackage[colorlinks=true,linkcolor=blue,citecolor=blue,urlcolor=blue]{hyperref}

\theoremstyle{plain}
\newtheorem{theorem}{Theorem}
\newtheorem{proposition}[theorem]{Proposition}
\newtheorem{lemma}[theorem]{Lemma}
\newtheorem{corollary}{Corollary}[theorem]
\theoremstyle{remark}
\newtheorem*{remark}{Remark}

\DeclareMathOperator{\Tr}{Tr}
\DeclareMathOperator{\supp}{supp}

\newcommand{\I}{\mathbb{I}}
\newcommand{\ket}[1]{|#1\rangle}
\newcommand{\bra}[1]{\langle#1|}
\newcommand{\swap}{\mathbb{F}}

\begin{document}

\newcommand{\PaperTitle}{Exact state exclusion and entanglement reuse in port-based teleportation}
\title{\PaperTitle}
\hypersetup{pdftitle={\PaperTitle},pdfauthor={Chithra Raj, Micha\l{} Studzi\'nski, Sergii Strelchuk}}
\author{Chithra Raj}
\email[Corresponding author\space]{chira@dtu.dk}
\affiliation{International Centre for Theory of Quantum Technologies, University of Gda\'nsk, 80-309 Gda\'nsk, Poland}
\affiliation{Center for Macroscopic Quantum States bigQ, Department of Physics,
Technical University of Denmark, Fysikvej 307, 2800 Kgs. Lyngby, Denmark}
\author{Micha\l{} Studzi\'nski}
\email{michal.studzinski@ug.edu.pl}
\affiliation{International Centre for Theory of Quantum Technologies, University of Gda\'nsk, 80-309 Gda\'nsk, Poland}
\author{Sergii Strelchuk}
\email{sergii.strelchuk@cs.ox.ac.uk}
\affiliation{Department of Computer Science, University of Oxford, OX1 3QD Oxford, United Kingdom}

\begin{abstract}
Consider $N$ qubits, one of which forms a Bell pair with a further qubit $C$, the remaining $N-1$ being independently maximally mixed. Although no measurement can identify with certainty which qubit is entangled with $C$, can one at least rule out one of the $N$ possibilities with certainty? We show that a joint measurement of $C$ and any three of the $N$ qubits suffices. Two never suffice, even when chosen adaptively. This result holds for maximally entangled pairs in arbitrary dimension. More generally, we obtain a necessary and sufficient condition for exact exclusion in terms of the largest Schmidt coefficient of the entangled pair.

In port-based teleportation, optimal identification of the entangled port maximizes the entanglement fidelity. For finitely many ports, the resulting channel is a mixture of the identity and a noise channel. We show that symmetric exact exclusion implements the noise channel alone, using the same entangled resource. When an unknown channel is applied to every port, this allows the contribution of teleportation noise to be estimated independently and subtracted when reconstructing output expectation values.

How much of the shared entanglement can be preserved while isolating the noise component? Although three ports suffice, considerably more can be preserved by measuring all $N$ ports. For qubits, measuring a random triple leaves the remaining pairs with a joint infidelity independent of $N$. A collective implementation of the same measurement reduces it to order $1/N$, with the optimal leading coefficient, while leaving the outcome statistics and output channel unchanged. Remarkably, the retained pairs can then outperform an equal number of fresh Bell pairs in a second round of port-based teleportation.
\end{abstract}

\maketitle

\section{Introduction}
\label{sec:introduction}

In standard quantum teleportation, Alice performs a Bell measurement on an unknown input and her half of a shared maximally entangled pair. Her message tells Bob which unitary correction to apply~\cite{bennett1993teleporting}. In port-based teleportation (PBT), introduced by Ishizaka and Hiroshima~\cite{ishizaka2008asymptotic,ishizaka2009quantum}, Alice and Bob share several entangled pairs. Alice's message tells Bob which of his systems, called ports, to keep. Since no correction is needed, Bob can apply the same quantum channel to every port before Alice's message arrives and select the appropriate output afterwards.

Consider deterministic PBT with $N$ maximally entangled pairs $A_iB_i$ of local dimension $d$. Alice measures the input $C$ jointly with $A_1,\ldots,A_N$ and announces a label $i$. Bob keeps $B_i$. To test how well the protocol transfers entanglement, let $C$ be maximally entangled with a reference $R$ and project $RB_i$ onto the original maximally entangled state. The success probability, averaged over Alice's outcomes, is the entanglement fidelity $F_{\rm out}$.

For each fixed $i$, the Bell test on $RB_i$ commutes with Alice's measurement. If performed first, it succeeds with probability $1/d^2$ and, by entanglement swapping, leaves $C$ maximally entangled with $A_i$. Alice's other ports are independently maximally mixed.

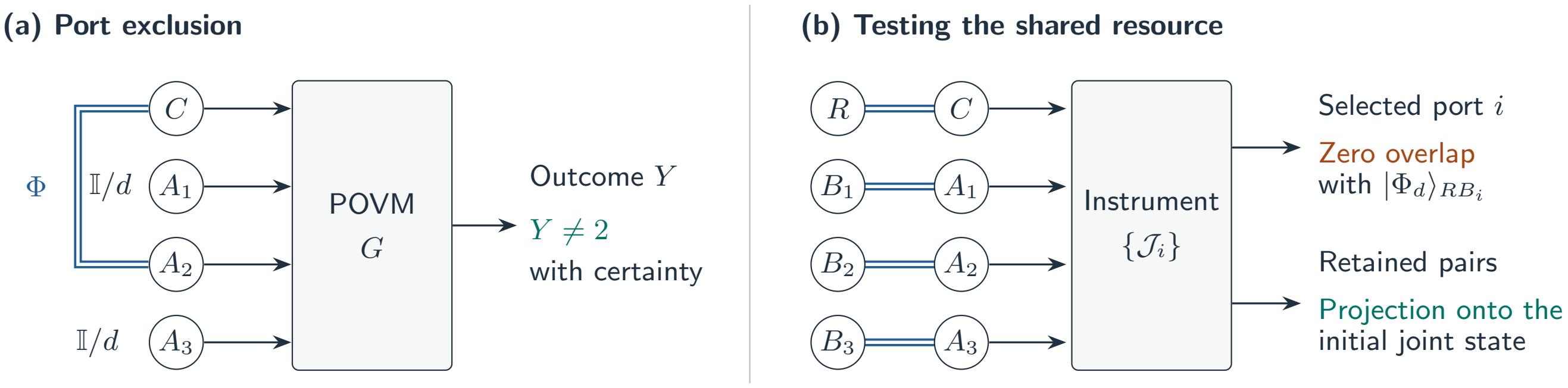
\begin{figure*}[t]
\centering
\begingroup
\definecolor{portblue}{HTML}{225F98}
\definecolor{portteal}{HTML}{007467}
\definecolor{portblack}{HTML}{1F3141}
\definecolor{portred}{HTML}{A44916}
\resizebox{0.98\textwidth}{!}{%
\begin{tikzpicture}[x=1cm,y=1cm,font=\sffamily\small,text=portblack,>=Stealth,
 dot/.style={circle,draw=portblack,fill=white,inner sep=0pt,minimum size=5.8mm},
 link/.style={draw=portblue,line width=0.7pt,double=white,double distance=1pt},
 arr/.style={->,draw=portblack,semithick},
 dev/.style={draw=portblack,fill=portblack!4,rounded corners=2pt,minimum height=3.12cm,minimum width=1.72cm,align=center}]
\node[anchor=west,font=\sffamily\bfseries] at (-.2,3.8) {(a) Port exclusion};
\node[anchor=west,font=\sffamily\bfseries] at (8.4,3.8) {(b) Testing the shared resource};
\draw[black!25] (7.97,-.04)--(7.97,4.04);
\node[dev] (a) at (3.9,1.66) {POVM\\[3pt]$G$};
\node[dev] (b) at (12.3,1.66) {Instrument\\[3pt]$\{\mathcal J_i\}$};
\foreach \reg/\other/\yy in {C/R/2.92,A_1/B_1/2.08,A_2/B_2/1.24,A_3/B_3/.40}{
 \draw[link] (8.92,\yy)--(10.25,\yy);
 \node[dot] at (8.92,\yy) {$\other$};
 \node[dot] at (10.25,\yy) {$\reg$};
 \node[dot] at (1.79,\yy) {$\reg$};
 \draw[arr] (2.09,\yy)--(3.03,\yy);
 \draw[arr] (10.55,\yy)--(11.38,\yy);
}
\draw[link] (1.49,2.92)--(.73,2.92)--(.73,1.24)--(1.49,1.24);
\node[portblue] at (.28,2.08) {$\Phi$};
\node at (.94,.4) {$\I/d$};
\node at (1.08,2.08) {$\I/d$};
\draw[arr] (a.east)--(5.46,1.66);
\node[align=left,anchor=west] at (5.48,1.66) {Outcome $Y$\\[6pt]\textcolor{portteal}{$Y\ne 2$}\\[2pt]with certainty};
\draw[arr] (b.east)++(0,.84)--(13.91,2.50);
\draw[arr] (b.east)++(0,-.84)--(13.91,.82);
\node[anchor=west,align=left] at (13.98,2.5) {Selected port $i$\\[4pt]\textcolor{portred}{Zero overlap}\\[-1pt]with $\ket{\Phi_d}_{RB_i}$};
\node[anchor=west,align=left] at (13.98,.82) {Retained pairs\\[4pt]\textcolor{portteal}{Projection onto the}\\[-1pt]initial joint state};
\end{tikzpicture}}
\endgroup
\caption{Two uses of the same effects $G_i=\mathcal J_i^\dagger(\I)$, illustrated for three ports. Double lines denote maximally entangled pairs. (a)~Here $S=2$, so exact exclusion permits only outcomes 1 and 3. (b)~Alice applies the instrument to $C,A_1,A_2,A_3$. For outcome $i$, Bob selects $B_i$. Equation~\eqref{eq:bridge} relates the average overlap on $RB_i$ to the exclusion error in (a). The joint fidelity of the retained pairs quantifies their disturbance and depends on the choice of instrument.}
\label{fig:experiments}
\end{figure*}

How well can Alice tell which port is entangled with $C$? To answer this, consider the $N$ conditional states with equal prior probabilities (Fig.~\ref{fig:experiments}). Let $S$ label the entangled port and $Y$ be the outcome of Alice's PBT measurement. In teleportation, the probability of outcome $i$ and a successful Bell test is $\Pr(Y=i\mid S=i)/d^2$. Summing over $i$ gives
\[
 F_{\rm out}=\frac{N}{d^2}\Pr(Y=S).
\]
Thus a measurement that optimally identifies the entangled port also maximizes the entanglement fidelity of PBT~\cite{ishizaka2009quantum,beigi2011simplified,leditzky2022pgm}.

With finitely many ports, even optimal deterministic PBT introduces noise. Let $F_e$ be the maximum entanglement fidelity with the given pairs. The standard PBT channel is
\[
 \mathcal T_{\rm PBT}=F_e\operatorname{id}+(1-F_e)\mathcal D_0,
\]
where $\mathcal D_0$ has zero entanglement fidelity (Sec.~\ref{sec:program}). A single Bell test on the output and reference distinguishes $\mathcal D_0$ from the identity with certainty. Alice's message alone cannot isolate the noise, since the conditional channel is the same for every outcome.

Can Alice implement $\mathcal D_0$ using the same shared pairs by changing only her measurement? Suppose Bob has already applied an unknown channel $\mathcal E$ to every port. With access to $\mathcal D_0$, Alice and Bob could estimate the contribution of teleportation noise in separate trials. Subtracting the estimated noise contribution from the standard PBT expectation values and dividing by $F_e$ recovers the corresponding expectation values for $\mathcal E$.

Why insist on zero entanglement fidelity? One can also reconstruct these expectation values by combining standard PBT with a uniformly random port. The resulting reconstruction has a larger sampling overhead, as measured by the sum of the absolute weights. For $N\ge3$, combining standard PBT with $\mathcal D_0$ minimizes this sum over all signed reconstructions~\cite{jing2026virtual} in which Bob simply selects a port (Theorem~\ref{thm:program}).

For measurements with the symmetries of PBT, implementing $\mathcal D_0$ is equivalent to achieving $F_{\rm out}=0$. In the discrimination experiment, Alice must therefore report a label $Y$ guaranteed to differ from $S$. This is \emph{exact state exclusion}. Ensembles that allow it are called \emph{antidistinguishable}~\cite{caves2002conditions,pusey2012reality,bandyopadhyay2014conclusive,heinosaari2018antidistinguishability}.

\emph{How many ports must Alice measure?}
A simple strategy already makes the error exponentially small. Alice measures $C$ and every port in the computational basis. Since $C$ and $A_S$ always agree, any mismatch rules out a port. Only when all outcomes coincide Alice makes a guesse, giving an exclusion error of $1/(Nd^{N-1})$.

We show that a joint measurement on $C$ and just three preselected ports eliminates the error for every $d\ge2$. Two ports never suffice, even if Alice chooses the second adaptively. Symmetrizing the three-port measurement therefore realizes $\mathcal D_0$ for every $N\ge3$ with only three ports per trial. More generally, if $CA_S$ is in a known pure state $\ket\psi$, exact exclusion using $m\ge3$ preselected ports is possible if and only if the largest squared Schmidt coefficient of $\ket\psi$ is at most $(m-2)/(m-1)$ (Sec.~\ref{sec:exclusion}).

\emph{If three ports suffice, why measure more?}
Measuring a triple leaves $N-3$ pairs untouched, but can disturb two of the $N-1$ pairs retained for reuse. The effects of a positive operator-valued measure (POVM) determine the outcome probabilities and the channel to Bob. The disturbance to the retained pairs depends on how Alice implements the POVM.

For qubits, the three-port construction gives two distinct implementations of the same POVM. Alice can choose a triple uniformly and apply the L\"uders rule, using the positive square root of each effect as the corresponding Kraus operator. Alternatively, she can average the effects over triples and then apply the L\"uders rule. We quantify disturbance by the \emph{joint infidelity}, the probability that the retained pairs fail a joint projection onto their initial state. For $N=100$, measuring a random triple gives a joint infidelity of $29.79\%$. The global implementation involves all $100$ ports and reduces it to $0.128\%$.

In every fixed dimension $d$, we construct a single POVM that Alice can implement using any number $m$ of ports between three and $N$. As $m$ grows, the joint infidelity of these implementations falls as $1/m$, with the optimal leading coefficient for $m$ preselected ports. Over all exact instruments on Alice's side, the minimum joint infidelity is
\[
 \frac{1}{4(d^2-2)N}+O_d(N^{-2}).
\]
This is also the minimum disturbance required to implement $\mathcal D_0$ by port selection. If Alice preselects the ports she can access, attaining this leading coefficient requires all but $o(N)$ of them. A L\"uders implementation of a symmetric exact POVM attains the optimum. For qubits we classify these POVMs and solve the optimization for every $N\ge3$.

\emph{How useful are the retained pairs in a second round?}
After global L\"uders exclusion, the retained pairs can outperform $N-1$ fresh Bell pairs in standard qubit PBT. Deterministic PBT can achieve higher fidelity with suitably correlated resources than with independent Bell pairs~\cite{ishizaka2009quantum,mozrzymas2018optimal}. The correlations induced by the first measurement increase the entanglement fidelity by $3/(8N^2)$ to leading order, even with the measurement designed for fresh pairs (Theorem~\ref{thm:reuse-pbt}).

A second round of exact exclusion is more sensitive to the information Alice retains from the first measurement. If Alice remembers the sampled triple and $N\ge6$, she can use three untouched pairs for a second exact exclusion. If only the announced label and the remaining pairs are retained and Bob simply selects a port, a second exact exclusion is impossible after either the sampled or the global implementation (Proposition~\ref{prop:second-round} and Corollary~\ref{cor:forgotten}). Reserving three fixed ports permits two exact exclusions while increasing the first-round joint infidelity by at most $O_d(N^{-2})$ (Corollary~\ref{cor:two-round}).

Previous work on entanglement recycling studies the disturbance caused by the square-root measurements of standard PBT~\cite{strelchuk2013recycling,StudzinskiMozrzymasKopszak2022,kopszak2026recycling} and derives a formula for the joint fidelity of unused pairs~\cite{companionpbtresource}. Here we optimize over all instruments subject to exact exclusion and ask how the choice of instrument affects each subsequent task.

\section{State exclusion and resource preservation}
\label{sec:setup}

Figure~\ref{fig:experiments} compares two experiments with the same POVM. One tests exclusion and the other tests resource preservation.

\subsection{Port exclusion}
State exclusion has applications in zero-error communication and channel exclusion~\cite{perry2015communication,havlicek2020simple,stratton2024choi,vijayan2026channels}. Here we study the ensemble that arises from the Bell test in PBT.

Let $N,d\ge2$ and let $A_1,\ldots,A_N,C$ each be a copy of $\mathbb C^d$ with a fixed orthonormal basis. Write $[N]=\{1,\ldots,N\}$ and $\bar A_i=\bigotimes_{k\ne i}A_k$, so the measured Hilbert space is $\mathcal H=A_1\otimes\cdots\otimes A_N\otimes C$. Denoting the canonical maximally entangled state by $\ket{\Phi_d}=d^{-1/2}\sum_{a=1}^d\ket{aa}$ and $\Phi=\ket{\Phi_d}\bra{\Phi_d}$, we define the $N$ signal projectors and normalized signal states
\begin{equation}
 \Pi_i=\Phi_{A_iC}\otimes\I_{\bar A_i},
 \qquad
 \sigma_i=\frac{\Pi_i}{d^{N-1}}
 \qquad(i\in[N]).
 \label{eq:signals}
\end{equation}
These are the signal states of deterministic PBT with maximally entangled resource pairs~\cite{ishizaka2008asymptotic,ishizaka2009quantum,studzinski2017port,mozrzymas2018optimal}. Each $\sigma_i$ has rank $d^{N-1}$. Tracing out $C$ leaves the ports in the same state $\I/d^N$ for every $i$.

Alice receives $\sigma_S$, where the unknown label $S$ is uniformly distributed on $[N]$. She measures a POVM $G=(G_i)_{i=1}^N$ on $\mathcal H$ and announces its outcome $Y$, asserting $S\ne Y$. Its exclusion error and the minimum are
\begin{equation}
\begin{gathered}
 p_{\mathrm{err}}(G)=\Pr(Y=S)=\frac1N\sum_{i=1}^N\Tr(\sigma_iG_i),\\
 P_{\mathrm{excl}}(N,d)=\min_G p_{\mathrm{err}}(G).
\end{gathered}
 \label{eq:exclusion-error}
\end{equation}
There is no inconclusive outcome. We call $G$ \emph{exact} if $p_{\rm err}(G)=0$. Since $\Tr(G_i\Pi_i)=\|\sqrt{G_i}\Pi_i\|_2^2$, where $\|X\|_2^2=\Tr(X^\dagger X)$, exactness is equivalent to the support condition~\cite{bandyopadhyay2014conclusive}
\begin{equation}
 G_i\Pi_i=0\qquad\text{equivalently}\qquad \supp(G_i)\subseteq\ker\Pi_i
 \label{eq:kernel-condition}
\end{equation}
for all $i$. Maximizing $p_{\rm err}(G)$ gives the optimal discrimination probability~\cite{helstrom1976quantum,holevo1973statistical,barnett2009quantum,bae2015quantum}
\begin{equation}
 P_{\rm disc}(N,d)=\max_G p_{\rm err}(G).
 \label{eq:discrimination-success}
\end{equation}

\subsection{Selecting an output and testing the other pairs}
\label{sec:two-tests}

In the second experiment Alice holds the input $C$ and the ports $A_1,\ldots,A_N$, Bob holds $B_1,\ldots,B_N$, and the reference $R$ is inaccessible. They start with
\begin{equation}
 \ket{\Psi_0}
 =\ket{\Phi_d}_{CR}\otimes\bigotimes_{k=1}^N\ket{\Phi_d}_{A_kB_k}.
 \label{eq:preservation-initial-state}
\end{equation}
Alice applies an instrument $\{\mathcal J_i\}$ with effects $G_i=\mathcal J_i^\dagger(\I)$. The maps $\mathcal J_i$ on $\mathcal H$ are completely positive and their sum is trace preserving. Alice may use independent local ancillas. The instrument acts trivially on $R$ and Bob's registers.

Set $L=d^{N-1}$ and $\omega_i=(\mathcal J_i\otimes\operatorname{id})(\ket{\Psi_0}\bra{\Psi_0})$, with $p_i=\Tr\omega_i$. The initial state is maximally entangled across Alice's registers and their purifiers. Hence $\Tr_{CA_1\cdots A_N}\omega_i=G_i^{\mathsf T}/(d^2 L)$ in the paired bases. By this we mean that $R$ and each $B_k$ carry the fixed basis of $C$ and $A_k$, so that $\ket{\Phi_d}$ has the same form on every pair. The normalized marginal $\rho^{(i)}_{RB_i}$ for $p_i>0$ satisfies
\begin{equation}
 p_i\Tr(\Phi_{RB_i}\rho^{(i)}_{RB_i})
 =\frac{\Tr(G_i\Pi_i)}{d^2 L}
 =\frac{\Tr(G_i\sigma_i)}{d^2}.
 \label{eq:remote-bell-exclusion}
\end{equation}
When Bob selects $B_i$ on outcome $i$, the channel has entanglement fidelity
\begin{equation}
 F_{\rm out}(G)=\sum_i p_i\Tr(\Phi_{RB_i}\rho^{(i)}_{RB_i})
 =\frac{N}{d^2}p_{\rm err}(G).
 \label{eq:bridge}
\end{equation}
We omit zero-probability outcomes. Exactness is equivalent to zero overlap with $\Phi_{RB_i}$ for every $i$ with $p_i>0$. With maximally entangled resources the pretty good measurement (PGM) maximizes $F_{\rm out}$~\cite{ishizaka2009quantum,studzinski2017port,leditzky2022pgm}. Writing this maximum as $F_e(N,d)$ gives
\begin{equation}
 \alpha_{N,d}:=P_{\rm disc}(N,d)=\frac{d^2}{N}F_e(N,d)
 \le \frac{d^2}{N}.
 \label{eq:discrimination-teleportation-normalization}
\end{equation}
At fixed $d$, $F_e(N,d)=1-O_d(N^{-1})$, so $P_{\rm disc}(N,d)\sim d^2/N$~\cite{studzinski2017port,mozrzymas2018optimal,christandl2021asymptotic}.

Let $\tau_i=p_i^{-1}\Tr_{CRA_iB_i}\omega_i$ denote the state of the retained pairs. Project them onto their initial state $\ket{\Phi_{\bar i}}=\bigotimes_{k\ne i}\ket{\Phi_d}_{A_kB_k}$. The average success probability defines the joint fidelity
\begin{equation}
 F_{\rm joint}(\mathcal J)
 =\sum_{i=1}^N p_i\bra{\Phi_{\bar i}}\tau_i\ket{\Phi_{\bar i}}.
 \label{eq:joint-definition}
\end{equation}
We quantify disturbance by the joint infidelity $1-F_{\rm joint}$, evaluated directly after Alice's instrument. Any further processing by Alice counts as part of the instrument, and Bob applies no correction to the retained ports. For $N\ge3$ we write $F_{\rm opt}^{(N,d)}$ for the maximum joint fidelity over exact instruments, or $F_{\rm opt}^{(N)}$ for qubits. Overlaps of this kind for the measurements of standard PBT are studied in Refs.~\cite{StudzinskiMozrzymasKopszak2022,companionpbtresource}. The effects determine $F_{\rm out}$, whereas $F_{\rm joint}$ depends on the full instrument.

\subsection{Symmetries}
Two symmetries leave the problem invariant. Let $V_\pi$ permute the port registers according to $\pi\in S_N$ while acting trivially on $C$, and let $W_U=U^{\otimes N}\otimes\overline U$ for $U\in U(d)$, where $\overline U$ is entrywise complex conjugation in the fixed basis. Then
\begin{equation}
 V_\pi\sigma_iV_\pi^\dagger=\sigma_{\pi(i)},
 \qquad W_U\sigma_iW_U^\dagger=\sigma_i.
 \label{eq:signal-symmetry}
\end{equation}
A POVM is \emph{permutation covariant} if $G_{\pi(i)}=V_\pi G_iV_\pi^\dagger$ for all $i,\pi$, \emph{collectively invariant} if $W_UG_iW_U^\dagger=G_i$ for all $i,U$, and \emph{symmetric} if it satisfies both. Under permutation covariance, the \emph{fiducial effect} $G_1$ determines $G_i=V_{(1i)}G_1V_{(1i)}^\dagger$. By covariant measurement reduction~\cite{holevo1973statistical,holevo1979covariant,eldar2004optimal,hayashi2016fourier,zhou2025geometrically,yao2026conclusive,diebra2026quantum}, twirling any POVM $G$ over $S_N\times U(d)$ yields a symmetric POVM
\begin{equation}
 \widehat G_i=
 \int_{U(d)}\frac1{N!}\sum_{\pi\in S_N}
 W_U V_\pi G_{\pi^{-1}(i)}V_\pi^\dagger W_U^\dagger\,dU
 \label{eq:effect-average}
\end{equation}
with unchanged average error $p_{\mathrm{err}}(\widehat G)=p_{\mathrm{err}}(G)$. Its conditional errors are equal, hence $\min_G\max_i\Tr(\sigma_iG_i)=P_{\mathrm{excl}}(N,d)$.

At a given error $\delta=p_{\mathrm{err}}(G)$, permutation covariance fixes the classical channel from $S$ to $Y$, because $S_N$ acts transitively on ordered pairs of distinct ports. In particular,
\begin{equation}
 \Pr(Y=i\mid S=s)=
 \begin{cases}
 \delta,&i=s,\\[1mm]
 (1-\delta)/(N-1),&i\ne s.
 \end{cases}
 \label{eq:symmetric-statistics}
\end{equation}
For a permutation-covariant exact POVM, $Y$ conditioned on $S=s$ is uniformly distributed over $[N]\setminus\{s\}$.

For a symmetric exact POVM $G$, we call its L\"uders implementation a \emph{L\"uders exclusion measurement}. The corresponding \emph{L\"uders exclusion instrument} has outcome maps $\mathcal J_i(X)=\sqrt{G_i}X\sqrt{G_i}$.

\section{Three ports suffice for exact~exclusion}
\label{sec:exclusion}

We first determine the smallest number of ports Alice must select in advance for a joint measurement with $C$. We then study how the answer changes when $C$ and the ports are held by separate parties or when the state on $A_SC$ is only partially entangled.

\subsection{The dimension-independent threshold}

\begin{theorem}[Minimum exclusion error and three-port sufficiency]
\label{thm:exact-threshold}
For the uniformly distributed signal states $\sigma_i=\Pi_i/d^{N-1}$ with $N\ge2$ and $d\ge2$,
\begin{equation}
 P_{\mathrm{excl}}(N,d)=
 \begin{cases}
  \displaystyle\frac{1-\sqrt{1-d^{-2}}}{2},&N=2,\\[2mm]
  0,&N\ge3.
 \end{cases}
 \label{eq:exact-exclusion-threshold}
\end{equation}
For $N\ge3$, sampling three ports uniformly and measuring only those three ports jointly with $C$ implements a permutation-covariant POVM with zero exclusion error. No protocol that acts on at most two ports in each run has zero exclusion error, even if the second port is chosen after a first measurement.
\end{theorem}

\begin{proof}
\emph{Two ports ($N=2$).}
Excluding one label identifies the other. In the support bases of Appendix~\ref{app:pure-and-luders} the two projectors split into $d$ independent two-dimensional blocks, each generated by two unit vectors of overlap $1/d$. Thus $\|\sigma_1-\sigma_2\|_1=2\sqrt{1-d^{-2}}$ and Helstrom's formula gives~\eqref{eq:exact-exclusion-threshold}~\cite{helstrom1976quantum,wang2016higher}.

\emph{Two ports among $N>2$.}
Alice can announce a label $i$ only if she has measured port $A_i$. Otherwise the state of the measured registers given $S=i$ is maximally mixed, and every nonzero effect has positive probability. For two ports fixed in advance this leaves the impossible two-port problem. Lemma~\ref{lem:two-ports} below extends the conclusion to ports chosen adaptively. Independent sampling cannot help since each sampled branch must be exact.

\emph{Three qubit ports ($N=3, d=2$).}
Let $U_0\ket0=\ket1$, $U_0\ket1=-\ket0$, and $T=\I_{A_1A_2A_3}\otimes(U_0)_C$, so that $T\Pi_iT^\dagger=P^-_{A_iC}\otimes\I_{A_jA_k}$ for $\{i,j,k\}=\{1,2,3\}$, where $P^-_{ab}$ projects onto $(\ket{01}-\ket{10})/\sqrt2$. With $\swap_{ab}$ the swap operator and $Q_{ab}=\I-P^-_{ab}=(\I+\swap_{ab})/2$ the triplet projector, define
\[
 \Gamma_i=Q_{A_iC}Q_{A_jA_k},\qquad \Gamma=\Gamma_1+\Gamma_2+\Gamma_3.
\]
Each $\Gamma_i$ is a product of commuting projections on disjoint pairs and annihilates $P^-_{A_iC}\otimes\I_{A_jA_k}$. Because every permutation of the four qubits permutes the three pairings, $\Gamma$ commutes with every swap and hence with each $\Gamma_i$. Let $X$ be the sum of all six swaps on the four qubits and $Z=\sum_{i=1}^3 \swap_{A_iC}\swap_{A_jA_k}$, so $4\Gamma=3\I+X+Z$. The projector onto the totally antisymmetric subspace of three qubits vanishes. Hence $\I-\swap_{ab}-\swap_{ac}-\swap_{bc}+\swap_{ab}\swap_{bc}+\swap_{bc}\swap_{ab}=0$. Summing over all four triples shows that the eight $3$-cycles sum to $2X-4\I$. Expanding $X^2$ gives $X^2=6\I+3(2X-4\I)+2Z$, and eliminating $Z$ yields
\begin{equation}
 \Gamma=\I+\frac{(X-2\I)^2}{8}\succeq\I.
 \label{eq:three-port-normalization}
\end{equation}
Since $\Gamma$ is invertible and commutes with each $\Gamma_i$, the operators $E_i=\Gamma^{-1/2}\Gamma_i\Gamma^{-1/2}=\Gamma^{-1}\Gamma_i$ form a POVM sharing the ranges of $\Gamma_i$. Conjugating back via $G_i=T^\dagger E_iT$ gives a permutation-covariant exact exclusion POVM by~\eqref{eq:kernel-condition}.

\emph{Reduction from arbitrary $d\ge2$ to qubits.}
For three ports of local dimension $d>2$, define the two-dimensional coordinate-plane projectors
\begin{equation}
 \Lambda_{ab}=\ket a\bra a+\ket b\bra b
 \qquad(1\le a<b\le d),
 \label{eq:coordinate-plane}
\end{equation}
and apply $K_{ab}=\Lambda_{ab}/\sqrt{d-1}$ to $C$, with $\sum_{a<b}K_{ab}^\dagger K_{ab}=\I$. On $\sigma_i$, outcome $ab$ occurs with probability $2/[d(d-1)]$ and leaves $A_iC$ in $(\ket{aa}+\ket{bb})/\sqrt2$. The other ports remain independently maximally mixed. Measure each port with $\{\Lambda_{ab},\I-\Lambda_{ab}\}$. If any port lies outside the plane, choose one such port uniformly and announce it. This cannot be $i$. Otherwise we have the three-port qubit signal and apply the POVM above. The resulting POVM is permutation covariant.

\emph{Extension from three to $N\ge3$ ports.}
Sample a triple $D\subseteq[N]$ uniformly. Apply the exact POVM $\{H_i^D\}_{i\in D}$ to $C$ and the ports in $D$. For $S\in D$ the reduced state is a three-port signal. Otherwise every label in $D$ is valid. The resulting covariant POVM has effects
\begin{equation}
 G_i^{(N)}=\frac1{\binom N3}\sum_{\substack{|D|=3\\i\in D}}H_i^D\otimes\I_{\bar D},
 \label{eq:three-port-subsampling}
\end{equation}
as claimed.
\end{proof}

\begin{lemma}[Two ports never suffice]
\label{lem:two-ports}
Let $N\ge2$ and $d\ge2$. Suppose that in every run Alice acts on $C$ and on at most two ports. The first port may depend on the outcome of a measurement on $C$, and the second on the outcome of a measurement on $C$ and the first port. Then the exclusion error is strictly positive.
\end{lemma}

\begin{proof}
Suppose the protocol is exact. Its error is a nonnegative average over the independent classical randomness, so we may fix the random choices at a value giving zero error. Alice first applies an instrument on $C$ with outcomes $\beta$ and effects $E_\beta$. She then chooses a port, say $A_1$, and applies an instrument on $A_1C$ with outcomes $\alpha$. Let $M_\alpha$ denote the effects of the two steps combined, so that $\sum_\alpha M_\alpha=\I_{A_1}\otimes E_\beta$. In branch $(\beta,\alpha)$ she selects a second port $A_j$, measures $A_1A_jC$ and announces $1$ or $j$, the only labels whose ports she has measured. On these three registers put $\Pi_1=\Phi_{A_1C}\otimes\I_{A_j}$ and $\Pi_j=\Phi_{A_jC}\otimes\I_{A_1}$. The effects $G_1,G_j$ of the whole branch obey
\begin{equation}
 G_1+G_j=M_\alpha\otimes\I_{A_j},
 \qquad G_1\Pi_1=0,
 \qquad G_j\Pi_j=0.
 \label{eq:two-port-branch}
\end{equation}
A branch that stops after one port is the case $G_j=0$.

For computational basis labels $x,y$, let $\ket{u_x}=\ket{\Phi_d}_{A_1C}\ket x_{A_j}$ and $\ket{v_y}=\ket{\Phi_d}_{A_jC}\ket y_{A_1}$. Equation~\eqref{eq:two-port-branch} gives $G_1\ket{u_x}=0$ and $G_j\ket{v_y}=0$, hence
\[
 \bra{v_y}(M_\alpha\otimes\I_{A_j})\ket{u_x}=\bra{v_y}G_j\ket{u_x}=0 .
\]
Contracting the Bell vector on $A_jC$ shows that the left-hand side equals $d^{-1/2}\,\bra{y}_{A_1}\bra{x}_C\,M_\alpha\ket{\Phi_d}_{A_1C}$. Since $x$ and $y$ are arbitrary, $M_\alpha\ket{\Phi_d}=0$ for every $\alpha$. Summing over $\alpha$ gives $(\I\otimes E_\beta)\ket{\Phi_d}=0$, so $E_\beta=0$ for every $\beta$. This contradicts $\sum_\beta E_\beta=\I$.
\end{proof}

\begin{remark}[Constant quantum depth]
At fixed $d$ the sampled protocol of Theorem~\ref{thm:exact-threshold} has quantum depth independent of $N$. For qubits the three-outcome POVM on four qubits can be implemented by a fixed unitary on six qubits and one readout.

A variant achieves exact exclusion at depth independent of both $N$ and $d$. For $d>2$, encode $0,\ldots,d-1$ in $\lceil\log_2 d\rceil$ bits. Measure all but the two most significant bits of $C$ and of each port in the sampled triple $D$ in parallel. If a port disagrees with $C$, announce it. Otherwise the common low bits leave $r\in\{2,3,4\}$ possible values for the two high bits. If $S\in D$, the high bits form a three-port signal of dimension $r$. If $S\notin D$, every label in $D$ is valid. In either case Alice can use the exact three-port POVM for dimension $r$ on the high bits. This requires at most eight data qubits, two ancillary qubits and a final readout. The finite set of unitaries admits exact synthesis from one-qubit and controlled-NOT gates~\cite{barenco1995elementary}. Sampling, register selection and classical feed-forward are free in this depth count.

\end{remark}

\begin{figure}[t]
\centering
\includegraphics[width=\columnwidth]{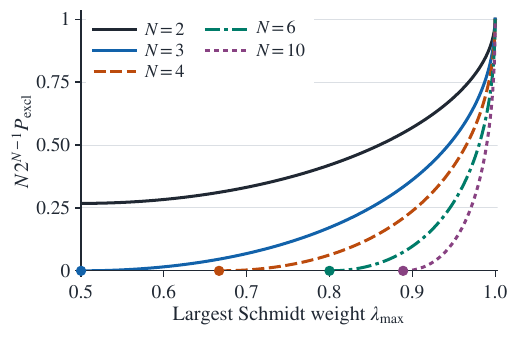}
\caption{Minimum exclusion error for a pure state of $CA_S$ on qubits, divided by the product-state error $1/(N2^{N-1})$. Dots mark the thresholds $\lambda_{\max}=(N-2)/(N-1)$, up to and including which exclusion is exact for $N\ge3$. No two-port instance has zero error. The normalization separates the onset of error above each threshold from the exponential decrease in the product-state error.}
\label{fig:pure-phase}
\end{figure}

\begin{table}[!tbp]
\caption{Conditions for exact exclusion of the PBT signal states under different measurement restrictions. For $N=2$, even a joint measurement cannot achieve exact exclusion. SEP denotes POVMs separable across $C:A$, and PPT denotes POVMs whose effects have positive partial transpose across $C:A$.}
\label{tab:access}
\centering
\setlength{\tabcolsep}{4pt}
\begin{tabular}{@{}lcccc@{}}
\toprule
&\multicolumn{3}{c}{$N=3$} & $N\ge4$ \\
\cmidrule(lr){2-4}
Access & $d=2$ & $d=3$ & $d\ge4$ & All $d$\\
\midrule
$C\to A$ & No & No & No & No \\
$A\to C$ & No & No & Yes & Yes \\
Two-way LOCC & No & Yes & Yes & Yes \\
SEP & No & Yes & Yes & Yes \\
PPT & Yes & Yes & Yes & Yes \\
Joint & Yes & Yes & Yes & Yes \\
\bottomrule
\end{tabular}
\end{table}

\subsection{Local measurements and classical communication}
\label{subsec:local-exclusion}

We give $C$ to one party and $A=A_1\cdots A_N$ to another. Local operations and classical communication (LOCC) across $C:A$ allow joint processing within $A$ and no additional shared entanglement. The recipient of the last message announces the label. Three qubit ports give a sharp separation. Exact exclusion is possible with effects that have positive partial transpose across $C:A$, but impossible with separable effects. Table~\ref{tab:access} summarizes the role of communication direction for these mixed entangled signals (compare product-state exclusion~\cite{manna2026nonlocality}).

\begin{theorem}[One-way communication from $C$ to $A$]
\label{thm:reference-first}
For every $N\ge2$ and $d\ge2$, the minimum exclusion error under one-way LOCC from $C$ to $A$ is
\begin{equation}
 P_{\mathrm{excl}}^{C\to A}(N,d)=\frac{1}{Nd^{N-1}}.
 \label{eq:reference-first-error}
\end{equation}
\end{theorem}

The computational-basis strategy in the Introduction attains this bound. Appendix~\ref{app:local-exclusion} proves optimality by identifying a common positive component of the conditional states on $A$.

A measurement on $A$ alone reveals nothing about $S$, but it can steer $C$ into a state that depends on $S$. For three qubit ports, measuring $A_1,A_2,A_3$ in the $X,Y,Z$ bases and using the results to choose a trine measurement on $C$ reduces the error from $1/12$ to $(1-\sqrt{2/3})/3$ (Appendix~\ref{app:local-exclusion}).
\begin{theorem}[Exact exclusion by local measurements across $C:A$]
\label{thm:local-classification}
The following statements hold for~\eqref{eq:signals} with $N\ge3$ and $d\ge2$.
\begin{enumerate}[leftmargin=*,label=(\roman*),nosep]
\item One-way communication $A\to C$ permits exact exclusion if and only if $N\ge4$ or $(N=3,\,d\ge4)$.
\item Two-way LOCC and $C:A$-separable POVMs (whose effects are sums of positive product operators) each permit exact exclusion if and only if $(N,d)\ne(3,2)$.
\item POVMs whose effects have positive partial transpose (PPT) across $C:A$ permit exact exclusion in every case. For $(N,d)=(3,2)$ the unique symmetric exact POVM is of this kind.
\end{enumerate}
\end{theorem}

For three qutrit ports, exact exclusion by LOCC requires two-way communication. The holder of $A$ retains a quantum register and sends a basis choice to the holder of $C$. The latter measures in the conjugate basis and returns the outcome, which determines the final measurement on $A$. Appendix~\ref{app:local-exclusion} gives the protocols and impossibility proofs.

\subsection{Entanglement requirements for exact exclusion}
\label{subsec:arbitrary-pure}

How much entanglement between $C$ and $A_S$ is needed to exclude a port with certainty? We allow unrestricted joint measurements and replace $\ket{\Phi_d}$ on $A_SC$ by a fixed, known bipartite pure state $\ket\psi$, keeping the remaining ports independently maximally mixed. In local Schmidt bases, write
\[
 \ket\psi=\sum_{a=1}^d\sqrt{\lambda_a}\ket{a,a},
 \quad \lambda_1\ge\cdots\ge\lambda_d\ge0,\quad
 \sum_a\lambda_a=1.
\]
We call the squared Schmidt coefficients $\lambda_a$ the Schmidt weights and set $\lambda_{\max}(\psi)=\lambda_1$. The signal states are now
\[
 \sigma_i(\psi)=\frac{\Pi_i(\psi)}{d^{N-1}},\qquad
 \Pi_i(\psi)=\ket{\psi}\bra{\psi}_{A_iC}\otimes\I_{\bar A_i}.
\]
The reduced state of $A_S$ can now differ from $\I/d$, so the ports alone may carry information about $S$. For $N\ge3$, however, the minimum error depends on the Schmidt spectrum only through $\lambda_1$.

\begin{theorem}[Minimum exclusion error for a general bipartite pure state]
\label{thm:pure-schmidt}
Let $\ket\psi\in\mathbb C^d\otimes\mathbb C^d$ have largest Schmidt weight $\lambda_1$. For the equiprobable signals $\sigma_i(\psi)$ with $N\ge2$, the minimum error $P_{\mathrm{excl}}(N,\psi)=\min_G N^{-1}\sum_i\Tr(\sigma_i(\psi)G_i)$ is
\begin{equation}
\begin{aligned}
 &P_{\mathrm{excl}}(N,\psi)\\
 &=
 \begin{cases}
  \frac12-\frac{1}{2d}\sum_{a=1}^d\sqrt{1-\lambda_a^2},&N=2,\\[2mm]
  0,&N\ge3,\ \lambda_1\le\tfrac{N-2}{N-1},\\[2mm]
  \dfrac{\Delta_N(\lambda_1)^2}{N^2d^{N-1}},&
  N\ge3,\ \lambda_1>\tfrac{N-2}{N-1},
 \end{cases}
\end{aligned}
 \label{eq:pure-schmidt-error}
\end{equation}
where $\Delta_N(\lambda_1)=\sqrt{1+(N-1)\lambda_1}-(N-1)\sqrt{1-\lambda_1}$.
\end{theorem}

\begin{proof}[Proof idea]
For $N\ge3$ and each $a$, consider the basis strings for which there exists an $i$ such that all ports $A_j$ with $j\ne i$ have Schmidt-basis index $a$ and the indices of $A_i$ and $C$ coincide. Each resulting subspace is invariant under every signal projector. Its $N$ pure signals have common overlap $\lambda_a$, so their exclusion threshold is $(N-2)/(N-1)$~\cite{johnston2025tight,diebra2026quantum}. At most one Schmidt weight can exceed it. On the remaining subspace a Schmidt-basis measurement always finds a mismatch. Appendix~\ref{app:pure-and-luders} computes the error including the two-port case.
\end{proof}

For $N=2$, strict concavity of $\sqrt{1-x^2}$ makes the uniform Schmidt spectrum uniquely optimal. Three qubit ports require maximal entanglement for exact exclusion. With more ports, even weakly entangled states can suffice (Fig.~\ref{fig:pure-phase}).

\begin{figure*}[t]
\centering
\includegraphics[width=\textwidth]{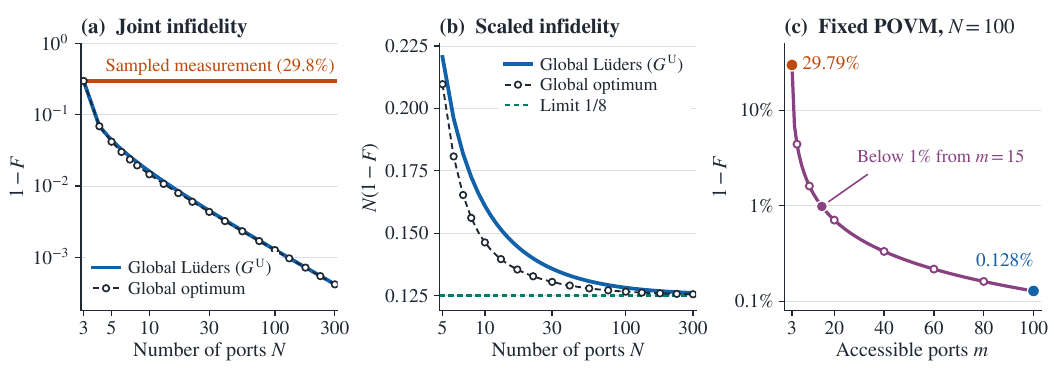}
\caption{Joint infidelity $1-F$ of the retained qubit pairs, with $F=F_{\rm joint}$. (a)~The two measurements in Eq.~\eqref{eq:two-implementations} have identical outcome statistics. The global L\"uders measurement approaches the optimum computed from Eq.~\eqref{eq:harmonic-root-optimality}. (b)~Both global strategies have limiting coefficient $1/8$. (c)~For $N=100$, the construction in Sec.~\ref{subsec:subset} implements the same POVM $G^{\mathrm U}$ for each subset size $m$. Its joint infidelity first falls below $1\%$ at $m=15$. The curve shows the achieved infidelity, which can exceed the minimum at finite $m$.}
\label{fig:joint}
\end{figure*}

\paragraph{Single-use channel exclusion.}
Consider the family of channels~\cite{chiribella2019causal,vijayan2026channels}
\[
 \mathcal R_s(\rho)=\rho_{A_s}\otimes
 \frac{\I_{\bar A_s}}{d^{N-1}},\qquad s\in[N].
\]
Each channel transmits its input unchanged to output $A_s$ and prepares the remaining outputs in a product of maximally mixed states. Given one use of $\mathcal R_s$ for a uniformly chosen, unknown $s$, the task is to report a label different from $s$ with certainty.

Prepare $\ket\psi_{XC}$, send $X$ through the channel and retain the ancilla $C$. The joint state available for measurement is
\[
 (\mathcal R_s\otimes\operatorname{id}_C)
 (\ket\psi\bra\psi_{XC})=\sigma_s(\psi).
\]
The support of the reduced state of $C$ has dimension at most $d$ and can be embedded isometrically in $\mathbb C^d$. Theorem~\ref{thm:pure-schmidt} thus applies to any finite ancilla. With all $N\ge3$ outputs accessible, the minimum entanglement entropy of a pure input for exact exclusion is
\begin{equation}
 E_{\min}=h_2\!\left(\frac1{N-1}\right) \quad\text{bits},
 \label{eq:probe-entropy}
\end{equation}
where $h_2(x)=-x\log_2 x-(1-x)\log_2(1-x)$ and $0\log_2 0=0$. Indeed, the spectrum $((N-2)/(N-1),1/(N-1),0,\ldots)$ majorizes every feasible spectrum, so it minimizes the entropy. This input has Schmidt rank two. A qubit ancilla therefore suffices in every input dimension $d\ge2$.

With access to all outputs, every pure product input has minimum error $1/(Nd^{N-1})$. For a fixed POVM the error is linear in the input state, so the same lower bound holds for every separable input. Under the stated channel model, an error below this threshold certifies entanglement between the input and the ancilla.

\paragraph{Entanglement and the number of accessible outputs.}
Suppose we may measure $C$ jointly with only $m$ outputs in a set $D$ chosen in advance, independently of $s$. For $m<N$, every $s\notin D$ gives the same state on the accessible systems,
\[
 \omega=\frac{\I_{A_D}}{d^m}\otimes\rho_C,\qquad
 \rho_C=\Tr_X(\ket\psi\bra\psi_{XC}),
\]
where $A_D=\bigotimes_{j\in D} A_j$. For $s\in D$, the accessible state is $\ket\psi\bra\psi_{A_sC}\otimes\I_{A_{D\setminus\{s\}}}/d^{m-1}$ and is supported on $\supp\omega$. Exactness forces each effect labeled by $i\notin D$ to vanish on $\supp\omega$. Compressing the remaining effects to this subspace gives a POVM for the $m$-port ensemble. Conversely, any exact $m$-port measurement suffices since every label in $D$ is valid when $s\notin D$. For $m=N$ this is simply the original ensemble. Independent randomization of $D$ cannot help, as each branch of positive probability must be exact.

One port leaves no alternative label in $D$, and two ports cannot achieve exact exclusion by Theorem~\ref{thm:pure-schmidt}. For $3\le m\le N$, exact exclusion is possible if and only if
\[
 \lambda_{\max}(\psi)\le\frac{m-2}{m-1}.
\]
The minimum entanglement entropy of a pure input is therefore $h_2(1/(m-1))$ bits. Three outputs suffice for a maximally entangled input. A pure input attaining~\eqref{eq:probe-entropy} requires access to all $N$ outputs.

\section{One POVM, two disturbance scales}
\label{sec:sample-global}

How much of the shared entanglement can Alice preserve while excluding a port with certainty? We return to maximally entangled pairs. To isolate the role of the instrument, we fix the qubit POVM of Eq.~\eqref{eq:three-port-subsampling} and vary its implementation. In the \emph{sampled measurement}, Alice applies the three-port L\"uders exclusion instrument to $C$ and a uniformly chosen triple $D$. The \emph{global L\"uders measurement} uses the averaged effects on $C$ and all $N$ ports.

For $i\in D$ write $\widetilde H_i^D=H_i^D\otimes\I_{\bar D}$ for the embedded three-port effect, and set $\widetilde H_i^D=0$ for $i\notin D$. The averaged effects are $G_i^{\mathrm U}=\mathbb E_D\,\widetilde H_i^D$ by Eq.~\eqref{eq:three-port-subsampling}, where the superscript stands for the uniform average over triples. Taking the positive square root before or after averaging gives the respective instruments
\begin{align}
 \mathcal J_i^{\rm samp}(\rho)
 &=\binom N3^{-1}\sum_{D\ni i}
 \sqrt{\widetilde H_i^D}\,\rho\,\sqrt{\widetilde H_i^D},\nonumber\\
 \mathcal J_i^{\rm glob}(\rho)
 &=\sqrt{G_i^{\mathrm U}}\,\rho\,\sqrt{G_i^{\mathrm U}}.
 \label{eq:two-implementations}
\end{align}

In both implementations Alice announces only the port label $i$. When she samples a triple $D$, she may also keep a private classical record of $D$. The individual terms of the sum in Eq.~\eqref{eq:two-implementations}, including their common weight, describe the refined outcomes $(D,i)$. Discarding the record gives $\mathcal J_i^{\rm samp}$.

Both maps have effect $G_i^{\mathrm U}$ and hence give the same probability of $i$ on every input. Conditional on $i$ alone, the state of Bob's registers and the reference is also the same (Sec.~\ref{sec:two-tests}). Keeping the record leaves the channel to Bob unchanged, but can affect how the remaining pairs can be reused.

For $N=100$, the sampled measurement leaves $97$ pairs untouched and concentrates the disturbance on two retained pairs. The joint infidelity of all $99$ retained pairs is $29.79\%$, compared with $0.128\%$ for the global L\"uders measurement (Fig.~\ref{fig:joint}). If Alice keeps the record of $D$, she can identify the $97$ untouched pairs and use them alone in a second round of PBT (Sec.~\ref{subsec:second-pbt}).

\paragraph{Sampled measurement.}
For every $D$, the $N-3$ untouched pairs contribute unit fidelity, leaving only the two retained pairs of the three-port experiment. To evaluate this fidelity, recall the projectors $\Gamma_i$ in the proof of Theorem~\ref{thm:exact-threshold}. Each projects onto the tensor product of two spin-one subspaces. Its range contains one copy of each total spin $J=2,1,0$, of dimensions $5,3,1$, respectively. On four qubits the sum $X$ of the six swaps is the total spin squared. Thus Eq.~\eqref{eq:three-port-normalization} gives eigenvalues $3,1,3/2$ for $\Gamma$ on these sectors. The nonzero eigenvalues of $\Gamma^{-1}\Gamma_i$ are therefore $1/3,1,2/3$ with multiplicities $5,3,1$. The fractional eigenvalues show that the three-port POVM is nonprojective. Applying Eq.~\eqref{eq:instrument-reduction-all-d} of Sec.~\ref{sec:preservation} to the three-port L\"uders exclusion instrument gives
\begin{equation}
 F_{\rm joint}(\mathcal J^{\rm samp})
 =\frac{(5/\sqrt3+3+\sqrt{2/3})^2}{64}
 \simeq0.702086 .
 \label{eq:sampled-fidelity}
\end{equation}

\paragraph{Global L\"uders measurement.}
For the same POVM on $N$ ports we obtain
\begin{equation}
 1-F_{\rm joint}(\mathcal J^{\rm glob})=\frac{1}{8N}+O(N^{-2}).
 \label{eq:global-comparison}
\end{equation}
The general construction in Appendix~\ref{app:sharp-coefficient} gives this expansion for $d=2$. It uses the same three-port effects because the symmetric exact POVM for three qubit ports is unique (Theorem~\ref{thm:seed-classification}). The sampled measurement has a constant-depth implementation (Sec.~\ref{sec:exclusion}). The depth required for the global implementation remains open.

Could a different POVM or a different implementation reduce the leading coefficient, or even make the joint infidelity decay faster than $1/N$?

\section{The minimum disturbance of exact exclusion}
\label{sec:preservation}

We now optimize over all instruments in the resource experiment of Sec.~\ref{sec:two-tests}, for every $d\ge2$. Exact exclusion fixes the overlap on $RB_i$ to zero whenever $p_i>0$. Maximizing the joint fidelity of the retained pairs still requires choosing both the effects and their physical implementation.

\subsection{From instruments to a single effect}

The unused-port overlap formula of Ref.~\cite{companionpbtresource} gives the joint fidelity of a L\"uders exclusion instrument. We derive the formula below and show that the L\"uders rule maximizes this fidelity for each fixed symmetric exact POVM, even with local ancillas and outcome-dependent processing.

\begin{theorem}[Optimal joint fidelity under exact exclusion]
\label{thm:instrument-optimality}
Let $N\ge3$ and $d\ge2$. For any symmetric exact POVM $G$, let $\mathcal L^G$ denote its L\"uders exclusion instrument. Every instrument $\mathcal J$ on Alice's registers with effects $G$ satisfies
\begin{equation}
 F_{\rm joint}(\mathcal J)
 \le F_{\rm joint}(\mathcal L^G)
 =\frac{N\left(\Tr\sqrt{G_1}\right)^2}{(d^2-1)d^{2N}}.
 \label{eq:instrument-reduction-all-d}
\end{equation}
An instrument attaining $F_{\mathrm{opt}}^{(N,d)}$ among all exact exclusion instruments on Alice's registers is obtained by maximizing $\Tr\sqrt{G_1}$ over symmetric exact POVMs and applying the L\"uders rule.
\end{theorem}
\begin{proof}
Average the instrument over port permutations and collective unitaries. For $g=(\pi,U)$ set $W_g=V_\pi W_U$ and
\[
 \mathcal J^g_i(X)=W_g\mathcal J_{\pi^{-1}(i)}
        (W_g^\dagger XW_g)W_g^\dagger .
\]
The state~\eqref{eq:preservation-initial-state} is invariant under the simultaneous action of $W_g$ on $CA_1\cdots A_N$ and $\overline W_g$ on $RB_1\cdots B_N$. This transformation permutes the retained-pair tests in the same way as the outcomes. Both exactness and the joint fidelity are therefore preserved. Linearity of~\eqref{eq:joint-definition} in the unnormalized branches gives a twirled instrument with symmetric effects and unchanged joint fidelity. If $G$ is already symmetric, this averaging leaves every effect unchanged.

Fix one such effect $G_i$ and set $H=\sqrt{G_i}$, $Q_i=\I_{CA_i}-\Phi_{CA_i}$. Exactness implies that the support of $H$ is contained in the range of $Q_i\otimes\I_{\bar A_i}$. Collective invariance and irreducibility of $\overline U_C\otimes U_{A_i}$ on the subspace orthogonal to $\ket{\Phi_d}_{CA_i}$ give
\begin{equation}
 \Tr_{\bar A_i}H=\nu Q_i,
 \qquad \nu=\frac{\Tr H}{d^2-1}.
 \label{eq:seed-square-root-marginal}
\end{equation}
Let $K_\alpha$ be Kraus operators of this branch. Write $Z_\alpha=\Tr_{\bar A_i}K_\alpha$ and $s=\sum_\alpha\|Z_\alpha\|_2^2$. For any operator $K$ on $\mathcal H$, contracting the retained pairs with $\bra{\Phi_{\bar i}}$ gives
\begin{equation}
 (\bra{\Phi_{\bar i}}\otimes\I)(K\otimes\I)\ket{\Psi_0}
 =\frac1L\bigl(\Tr_{\bar A_i}K\otimes\I_{RB_i}\bigr)\ket{\Phi_{d^2}},
 \label{eq:pair-contraction}
\end{equation}
where $\ket{\Phi_{d^2}}=\ket{\Phi_d}_{CR}\ket{\Phi_d}_{A_iB_i}$ is maximally entangled between $CA_i$ and $RB_i$. Indeed, each contraction $\bra{\Phi_d}_{A_kB_k}(Y_{A_k}\otimes\I)\ket{\Phi_d}_{A_kB_k}=\Tr Y/d$ takes a partial trace. The squared norm of the right-hand side of~\eqref{eq:pair-contraction} is $\|\Tr_{\bar A_i}K\|_2^2/(d^2L^2)$. Hence the branch contributes $s/(d^2L^2)$ to~\eqref{eq:joint-definition}.

Since $\sum_\alpha K_\alpha^\dagger K_\alpha=H^2$, write $K_\alpha=V_\alpha H$ using the inverse on $\supp H$, with $\sum_\alpha V_\alpha^\dagger V_\alpha$ the support projector. By the definition of $Z_\alpha$,
\[
 s=\sum_\alpha\Tr\bigl[(Z_\alpha^\dagger\otimes\I_{\bar A_i})V_\alpha H\bigr]
 =\sum_\alpha\Tr\bigl(X_\alpha^\dagger Y_\alpha\bigr),
\]
with $X_\alpha=(Z_\alpha\otimes\I_{\bar A_i})H^{1/2}$ and $Y_\alpha=V_\alpha H^{1/2}$. The Cauchy--Schwarz inequality for the Hilbert--Schmidt inner product, $\sum_\alpha\|Y_\alpha\|_2^2=\Tr H$ and Eq.~\eqref{eq:seed-square-root-marginal} give
\begin{align*}
 s^2
 &\le\Tr H\sum_\alpha\Tr\!\left[H(Z_\alpha^\dagger Z_\alpha\otimes\I_{\bar A_i})\right]\\
 &=\nu\Tr H\sum_\alpha\Tr(Q_iZ_\alpha^\dagger Z_\alpha)
 \le\nu\Tr H\,s.
\end{align*}
It follows that $s\le(\Tr H)^2/(d^2-1)$. The single operator $K=H$ attains equality by~\eqref{eq:seed-square-root-marginal}. Summing over the $N$ unitarily equivalent effects proves~\eqref{eq:instrument-reduction-all-d} and the reduction to L\"uders exclusion instruments.
\end{proof}

The optimization in Theorem~\ref{thm:instrument-optimality} is over instruments on Alice's registers, which include any processing she applies after the measurement. Unital maps applied by Bob to the retained ports are covered as well, since $\bra{\Phi_{\bar i}}(\I\otimes B)=\bra{\Phi_{\bar i}}(B^{\mathsf T}\otimes\I)$ turns their Kraus operators into those of a channel on Alice's side. Other local maps by Bob are outside the theorem and outside the definition of $F_{\rm opt}^{(N,d)}$.

\subsection{Sharp joint infidelity at fixed dimension}
\label{subsec:all-d-loss}

\begin{theorem}[Optimal infidelity in every fixed dimension]
\label{thm:all-d-loss}
For $N\ge3$ and $d\ge2$, put $\kappa=(N-1)(d^2-2)$ and $A_d=3/8+(d^2-3)/[8(d^2-2)^2]$. The maximum joint fidelity over all exact exclusion instruments on Alice's registers obeys the two bounds
\begin{equation}
\begin{aligned}
 1-F_{\mathrm{opt}}^{(N,d)}
 &\ge \frac{1}{6\kappa}+\frac{1}{18\kappa^2},\\
 1-F_{\mathrm{opt}}^{(N,d)}
 &\ge \frac{1}{4\kappa}-\frac{A_d}{(N-1)^2}.
\end{aligned}
 \label{eq:all-d-loss-finite}
\end{equation}
For every fixed $d\ge2$,
\begin{equation}
 1-F_{\rm opt}^{(N,d)}
 =\frac{1}{4(d^2-2)N}+O_d(N^{-2}).
 \label{eq:all-d-loss-asymptotic}
\end{equation}
Averaging the effects of Appendix~\ref{app:sharp-coefficient} uniformly over all triples gives a POVM whose global L\"uders measurement attains this leading term.
\end{theorem}

\begin{proof}[Proof idea]
On $\ker\Pi_1$ normalize $G_1$ to $X=N(d^2-1)G_1/d^2$ and let $\mathbb E_0$ denote normalized trace there. Then $\mathbb E_0 X=1$ and the joint fidelity is $(\mathbb E_0\sqrt X)^2$. Unit fidelity would require $X$ to be the identity. We refer to the ports $A_j$ with $j>1$ as spectator ports. For each such $j$, permutation covariance, exactness and completeness imply
\[
 \Tr(G_1\Pi_j)=\frac{\Tr\Pi_j}{N-1}.
\]
Together these constraints imply $\mathbb E_0[(X-\I)^2]\ge1/\kappa$. A weighted Cauchy--Schwarz inequality gives the infidelity bounds without requiring $X$ to be close to the identity in operator norm.

For the matching upper bound we choose the action of a symmetric three-port effect on the common kernel of the signals. This leaves exactness unchanged but fixes its marginal on a single spectator. After averaging over triples, the single-spectator terms account for $1/\kappa$ of the variance and the residual terms contribute only $O_d(N^{-2})$. The quadratic term in the expansion of $\sqrt X$ yields the factor $1/4$ in~\eqref{eq:all-d-loss-asymptotic}. Appendix~\ref{app:universal-bounds} proves both bounds and controls the remainder.
\end{proof}

\subsection{How many ports must be accessible?}
\label{subsec:subset}

The sampled measurement uses only three ports per run. We now allow Alice to select any fixed number $m$ of ports before the measurement.

\begin{corollary}[Number of accessible ports]
\label{cor:subset}
Let $3\le m\le N$. Alice selects a subset $D\subseteq[N]$ of size $m$ in advance, either deterministically or by classical sampling independent of the preparation. She acts only on $C$ and the ports in $D$. Among all such instruments achieving exact exclusion, the minimum joint infidelity of the $N-1$ retained pairs is
\begin{equation}
 \varepsilon_{N,m}^{(d)}=1-F_{\rm opt}^{(m,d)}.
 \label{eq:subset-exact}
\end{equation}
Fix $d$, set $c_d=1/[4(d^2-2)]$ and let $m=m(N)$. For each such sequence, as $N\to\infty$,
\begin{equation}
\begin{aligned}
 \varepsilon_{N,m}^{(d)}\to0 &\iff m\to\infty,\\
 \varepsilon_{N,m}^{(d)}=O(N^{-1}) &\iff m=\Theta(N),\\
 N \varepsilon_{N,m}^{(d)}\to c_d &\iff N-m=o(N),\\
 \varepsilon_{N,m}^{(d)}=\frac{c_d}{N}+O(N^{-2}) &\iff N-m=O(1).
\end{aligned}
\label{eq:subset-scales}
\end{equation}
\end{corollary}

\begin{proof}
Fix $D$ with selection probability $q_D>0$. For $i\notin D$, the reduction of $\sigma_i$ to the accessible registers is $\I/d^{m+1}$. Exactness forces the corresponding effect to vanish, since a nonzero positive effect has strictly positive expectation in this state. Thus Alice can announce only labels in $D$.

Let $\mathcal J^D$ be the instrument on those registers and $G^D$ its POVM. Conditioned on $S\in D$, the reduced ensemble is the uniform $m$-port ensemble. Since $\Pr(S\in D\mid D)=m/N$,
\[
 p_{\rm err}^{(N)}(G)=\frac mN\sum_D q_D\,p_{\rm err}^{(m)}(G^D).
\]
Every term is nonnegative, so each $G^D$ with $q_D>0$ must be exact.

The $N-m$ untouched pairs remain in their initial state, uncorrelated with the measured registers. Only the $m-1$ retained pairs in $D$ contribute to the infidelity. By linearity of Eq.~\eqref{eq:joint-definition} in the unnormalized branches,
\[
 F_{\rm joint}^{(N,d)}(\mathcal J)
 =\sum_D q_D F_{\rm joint}^{(m,d)}(\mathcal J^D)
 \le F_{\rm opt}^{(m,d)}.
\]
Any fixed subset with an optimal $m$-port instrument attains equality.

By Eq.~\eqref{eq:all-d-loss-finite}, the infidelity is bounded away from zero on every subsequence with bounded $m$. For $m\to\infty$, Eq.~\eqref{eq:all-d-loss-asymptotic} gives
\[
 \varepsilon_{N,m}^{(d)}=\frac{c_d}{m}\bigl(1+O_d(m^{-1})\bigr).
\]
This proves the first equivalence. Each of the remaining conditions on the infidelity implies $m\to\infty$. Hence $N \varepsilon_{N,m}^{(d)}$ stays bounded exactly when $m=\Theta(N)$, and tends to $c_d$ exactly when $m/N\to1$. In the latter regime,
\[
 \varepsilon_{N,m}^{(d)}-\frac{c_d}{N}
 =c_d\frac{N-m}{mN}+O_d(N^{-2}),
\]
which proves the last equivalence. If $N-m\le B$ for a fixed $B$, the remainder in the last line of Eq.~\eqref{eq:subset-scales} is uniformly $O_{d,B}(N^{-2})$.
\end{proof}

Accessing half the ports doubles the optimal leading coefficient. Matching the optimum to within $O_d(N^{-2})$ allows only a bounded number of inaccessible ports. These statements concern preselected subsets and impose no lower bound on circuit depth.

\paragraph{Three qubit ports.}
By Theorem~\ref{thm:instrument-optimality}, a L\"uders exclusion instrument attains the three-port optimum. For three qubit ports the symmetric exact POVM is unique (Theorem~\ref{thm:seed-classification}). Thus Eq.~\eqref{eq:sampled-fidelity} gives the best possible fidelity for \emph{any} protocol restricted to three preselected qubit ports. The minimum joint infidelity is therefore approximately $29.79\%$.

\paragraph{Keeping the POVM fixed.}
One can vary $m$ without changing the announced outcome statistics on any input. Choose $D$ uniformly from the $m$-subsets of $[N]$. For each triple $T$, let $\widetilde H_i^T$ denote the three-port effect of Appendix~\ref{app:sharp-coefficient}, extended by the identity outside $T$ and set to zero for $i\notin T$. On $D$ and $C$, perform the L\"uders exclusion measurement with averaged effects
\begin{equation}
 \overline G_i^D=\binom m3^{-1}
 \sum_{\substack{T\subseteq D\\ |T|=3}}\widetilde H_i^T.
 \label{eq:intermediate-effects}
\end{equation}
Only $i$ is announced. Each triple occurs in $\binom{N-3}{m-3}$ subsets, so its weight in $\mathbb E_D\overline G_i^D$ is
\[
 \frac{\binom{N-3}{m-3}}{\binom Nm\binom m3}=\binom N3^{-1}.
\]
The resulting POVM is therefore $\overline G^{[N]}$ for every $m$. For qubits this is $G^{\mathrm U}$ of Sec.~\ref{sec:sample-global}. We recover the sampled measurement at $m=3$ and the global L\"uders measurement at $m=N$.

The untouched pairs contribute unit fidelity. Theorem~\ref{thm:all-d-loss} applied to the $m$ accessible ports therefore gives
\begin{equation}
 1-F_{\rm joint}(\mathcal J^{[m]})
 =\frac{c_d}{m}+O_d(m^{-2})\qquad(m\to\infty),
 \label{eq:intermediate-loss}
\end{equation}
where $\mathcal J^{[m]}$ denotes this implementation. It attains the optimal leading term of Corollary~\ref{cor:subset} for every growing $m$. In particular, $m=\lfloor N^\alpha\rfloor$ realizes joint infidelity of order $N^{-\alpha}$ for every $0<\alpha\le1$ without changing the POVM at fixed $N$ [Fig.~\ref{fig:joint}(c)].

\section{Optimal measurements for qubit~ports}
\label{sec:seed-classification}

For qubits, symmetry allows us to maximize a collection of single-variable concave functions independently. This lets us quantify the improvement over the global L\"uders measurement for $G^{\mathrm U}$ at finite $N$. By Theorem~\ref{thm:instrument-optimality}, it suffices to optimize over symmetric exact POVMs. Existing results on state exclusion cover group orbits of pure states and irreducible mixed-state ensembles~\cite{johnston2025tight,yao2026conclusive,diebra2026quantum,zhou2025geometrically}. The PBT signals are mixed and the $S_N\times U(d)$ action is reducible. Completeness must therefore hold in each irreducible block. Solving these constraints leaves one free parameter for each interior spectator spin.

\subsection{Classification of symmetric qubit fiducial effects}

For $N\ge3$ and $d=2$, conjugating $C$ by $U_0=-i\sigma_y$ maps $\Phi_{A_1C}$ to the singlet. Since $U_0\overline UU_0^\dagger=U$ for $U\in SU(2)$, the collective action becomes $U^{\otimes(N+1)}$. Exactness confines $G_1$ to the triplet of $A_1C$ tensored with the spectators $A_2\cdots A_N$.

By Schur--Weyl duality~\cite{studzinski2017port,mozrzymas2018optimal,hayashi2016group,StudzinskiMozrzymasKopszak2022}, the spectator spins $j_r$ and their multiplicities $m_r$ are
\begin{equation}
 j_r=\frac{N-1}{2}-r,
 \qquad
 m_r=\binom{N-1}{r}-\binom{N-1}{r-1}
 \label{eq:seed-spin-multiplicity}
\end{equation}
for $0\le r\le\lfloor(N-1)/2\rfloor$, with $\binom{N-1}{-1}=0$. Coupling spin $j_r$ to the triplet~\cite{varshalovich1988quantum} gives projectors $P_+^{(r)},P_0^{(r)},P_-^{(r)}$ onto the allowed total spins $j_r+1,j_r,j_r-1$, respectively. Schur's lemma gives the invariant positive operators supported on $\ker\Pi_1$ in the form
\begin{equation}
\begin{aligned}
 G_1=&
 \sum_{r=0}^{\lfloor(N-1)/2\rfloor}a_rP_+^{(r)}
 +\sum_{r=0}^{\lfloor(N-2)/2\rfloor}b_rP_0^{(r)}\\
 &+\sum_{r=0}^{\lfloor(N-3)/2\rfloor}c_rP_-^{(r)},
 \qquad a_r,b_r,c_r\ge0,
\end{aligned}
 \label{eq:invariant-seed}
\end{equation}
with $G_i=V_{(1i)}G_1V_{(1i)}^\dagger$ by permutation covariance.

For $1\le r\le k:=\lfloor(N-3)/2\rfloor$, three sectors have total spin $j_r$. Coupling the ports first gives only two irreducible blocks at this spin. Completeness thus imposes two equations on three eigenvalues, leaving one free parameter. Appendix~\ref{app:orbit-coefficients} gives the ranks, coefficients~\eqref{eq:orbit-coefficients} and endpoint values (Table~\ref{tab:seed-terminal}).

\begin{theorem}[Classification of symmetric qubit fiducial effects]
\label{thm:seed-classification}
For $k=\lfloor(N-3)/2\rfloor$, Eq.~\eqref{eq:invariant-seed} generates an exact POVM if and only if all three conditions below hold.
\begin{enumerate}[leftmargin=*,nosep]
\item $a_0=\frac1N$, $b_0=\frac{2}{N-1}$, and $a_1=\frac{N-3}{(N-1)(N-2)}$.
\item The interior parameters $b_1,\ldots,b_k$ lie independently in
\begin{equation}
 0\le b_r\le u_r:=\min\left\{\frac1{\beta_r^+},\frac1{\beta_r^-}\right\}
 \qquad(1\le r\le k),
 \label{eq:seed-intervals}
\end{equation}
determining the coupled outer coefficients via
\begin{equation}
 a_{r+1}=\frac{1-\beta_r^+b_r}{\alpha_{r+1}},
 \qquad
 c_{r-1}=\frac{1-\beta_r^-b_r}{\gamma_{r-1}}
 \qquad(1\le r\le k).
 \label{eq:seed-bulk}
\end{equation}
\item The terminal low-spin coefficients $b_{k+1},c_k$ take the parity-dependent values in Table~\ref{tab:seed-terminal}.
\end{enumerate}
The symmetric exact POVM is unique for $N=3,4$. For $N=5$ the symmetric exact POVMs form a one-parameter family, $0\le b_1\le1/2$.
\end{theorem}

At $N=3$ the unique fiducial effect has $(a_0,b_0,c_0,a_1)=(1/3,1,2/3,0)$. For general $N$, the averaged POVM $G^{\mathrm U}$ of Sec.~\ref{sec:sample-global} has interior eigenvalues
\begin{equation}
 b_r^{\mathrm{U}}
 =\frac{4}{3N}\left(1+\frac{(2j_r-1)(2j_r+3)}{2(N-1)(N-2)}\right).
 \label{eq:u-stat-br}
\end{equation}
Appendix~\ref{app:orbit-coefficients} derives these expressions along with the classification.

\subsection{Optimal infidelity for qubits}
\label{subsec:qubit-optimum}

By Theorem~\ref{thm:instrument-optimality}, maximizing the joint fidelity of the retained qubit pairs is equivalent to maximizing $T(G_1)=\Tr\sqrt{G_1}$. Because varying $b_r$ changes only $a_{r+1},b_r,c_{r-1}$, this decouples into $k=\lfloor(N-3)/2\rfloor$ independent scalar problems given by
\begin{equation}
\begin{gathered}
 T(G_1)=T_{\mathrm{fixed}}+\sum_{r=1}^k f_r(b_r),\\
 f_r(b)=A_r\sqrt{1-\beta_r^+b}+B_r\sqrt b+C_r\sqrt{1-\beta_r^-b},
\end{gathered}
 \label{eq:separated-trace}
\end{equation}
with positive weights $A_r=m_{r+1}(N-2r)/\sqrt{\alpha_{r+1}}$, $B_r=m_r(N-2r)$, and $C_r=m_{r-1}(N-2r)/\sqrt{\gamma_{r-1}}$.

\begin{theorem}[Optimal symmetric qubit measurement]
\label{thm:qubit-optimum}
For each $1\le r\le k$, the maximizer $b_r^\star$ of $f_r$ on $[0,u_r]$ is the unique interior solution of
\begin{equation}
\begin{gathered}
 \frac{1}{\sqrt{b_r}}
 =\frac{p_+}{\sqrt{a_{r+1}(b_r)}}
  +\frac{p_-}{\sqrt{c_{r-1}(b_r)}},\\
 p_+=\frac{j_r+1}{2j_r+1},
 \qquad p_-=\frac{j_r}{2j_r+1}.
\end{gathered}
 \label{eq:harmonic-root-optimality}
\end{equation}
Together with the fixed coefficients these roots determine the unique optimal symmetric fiducial effect.
\end{theorem}
\begin{proof}
Each $f_r$ is strictly concave. Its derivative tends to $+\infty$ at the left endpoint and $-\infty$ at the right. Substitution of the multiplicity ratios in Appendix~\ref{app:orbit-coefficients} reduces $f_r'(b)=0$ to~\eqref{eq:harmonic-root-optimality}.
\end{proof}

\paragraph{Five ports.}
Here $b=b_1\in[0,1/2]$, $a_2=1/2-b$ and $c_0=4/5-b$. For the POVM $G^{\mathrm U}$ obtained by averaging over triples, $b=29/90$. Solving~\eqref{eq:harmonic-root-optimality} gives $b^\star\simeq 0.280884$. The joint fidelity increases from $0.955877$ to $0.958061$. Thus $m=5$ is the first subset size for which optimizing the POVM improves on the L\"uders exclusion measurement with effects~\eqref{eq:intermediate-effects}.

\section{Channel programming and resource reuse}
\label{sec:program}

The isotropic form of the output state identifies the channel produced by symmetric exact exclusion with the noise component of standard PBT. This allows us to recover output expectation values for an unknown channel from copies of its Choi state. We then ask how well the remaining copies can be reused.

\subsection{Channels at the two extrema}

Use the normalized Choi convention $J(\mathcal E)=(\operatorname{id}\otimes\mathcal E)(\Phi)$. For a symmetric POVM, $p_i=1/N$ in the experiment of Sec.~\ref{sec:two-tests}. By~\eqref{eq:remote-bell-exclusion} and collective invariance, the conditional state on $RB_i$ is
\begin{equation}
 J_f=f\Phi+(1-f)\frac{\I-\Phi}{d^2-1},
 \qquad f=F_{\rm out}(G).
 \label{eq:isotropic}
\end{equation}
The representation $U\mapsto U_R\otimes\overline U_{B_i}$ decomposes into the invariant subspace spanned by $\ket{\Phi_d}$ and its irreducible orthogonal complement. Permutation covariance makes the coefficients independent of $i$. As $\Tr_{B_i} J_f=\I_R/d$, each outcome has probability $1/N$ for every input. Equation~\eqref{eq:isotropic} is the Choi state of the conditional channel $\mathcal D_f=f\operatorname{id}+(1-f)\mathcal D_0$, where
\begin{equation}
 \mathcal D_0(X)=\frac{d\,\Tr(X)\I-X}{d^2-1}.
 \label{eq:negative}
\end{equation}
For $N\ge3$, symmetric exact exclusion realizes $\mathcal D_0$ directly. With $F=F_e(N,d)$, the standard PBT channel is $F\operatorname{id}+(1-F)\mathcal D_0$. For qubits, $\mathcal D_0$ sends a pure input to a state with overlap $2/3$ with the orthogonal state. It is the optimal universal NOT channel~\cite{buzek1999unot}. Zero overlap in~\eqref{eq:remote-bell-exclusion} concerns the maximally entangled test, so it is compatible with nonzero input-output fidelity on pure states.

The minimum disturbance for implementing $\mathcal D_0$ by port selection is exactly $1-F_{\rm opt}^{(N,d)}$ for $N\ge3$. Indeed, any instrument realizing $\mathcal D_0$ has zero entanglement fidelity and hence is exact by Eq.~\eqref{eq:bridge}. Conversely, Theorem~\ref{thm:instrument-optimality} gives an optimal exact instrument with symmetric effects, so it realizes $\mathcal D_0$ by Eq.~\eqref{eq:isotropic}.

\subsection{Optimal signed reconstruction within the port model}

Given $N$ copies of $J(\mathcal E)$ for an unknown channel on $\mathbb C^d$, Alice applies a fixed POVM to the input and her halves of the copies. Bob outputs the indicated port without decoding. Acting with $\mathcal E$ on Bob's halves commutes with Alice's measurement. Trace preservation makes its action on discarded ports irrelevant, so a symmetric protocol implements $\mathcal E\circ\mathcal D_f$.

Following Ref.~\cite{jing2026virtual}, minimize $W=\sum_j|w_j|$ subject to $\sum_j w_j\mathcal T_j(\mathcal E)=\mathcal E$ for every channel $\mathcal E$. The real coefficients $w_j$ and deterministic protocols $\mathcal T_j$ are independent of $\mathcal E$. Each protocol includes all measurement outcomes.

\begin{theorem}[Optimal signed weight for port selection]
\label{thm:program}
Let $F_+=F_e(N,d)$ and $F_-=NP_{\rm excl}(N,d)/d^2$. For $N,d\ge2$, the minimum weight in the above model is
\begin{equation}
 W_{\rm port}=\frac{2-F_+-F_-}{F_+-F_-}
 =\begin{cases}
 d\sqrt{d^2-1},&N=2,\\[1mm]
 2/F_+-1,&N\ge3.
 \end{cases}
 \label{eq:weight}
\end{equation}
\end{theorem}
\begin{proof}
Twirling preserves both extrema, so the PGM $M_i=\Sigma^{-1/2}\sigma_i\Sigma^{-1/2}+(\I-P_\Sigma)/N$, where $\Sigma=\sum_i\sigma_i$ has support projector $P_\Sigma$ and the inverse is taken on that support, and a symmetric minimum-error exclusion measurement realize $\mathcal T_\pm(\mathcal E)=\mathcal E\circ\mathcal D_{F_\pm}$. The signals differ, hence $F_+>F_-$. The affine dependence in~\eqref{eq:isotropic} gives
\begin{equation}
 \mathcal E=\frac{1-F_-}{F_+-F_-}\mathcal T_+(\mathcal E)
 -\frac{1-F_+}{F_+-F_-}\mathcal T_-(\mathcal E).
 \label{eq:program}
\end{equation}
Conversely, take $\mathcal E=\operatorname{id}$. By~\eqref{eq:bridge} each deterministic term has Bell overlap in $[F_-,F_+]$, even without symmetry. Trace preservation gives $\sum_jw_j=1$. If $a$ is the total positive weight, then
$1\le aF_+-(a-1)F_-$. Thus $W=2a-1$ is at least the weight in~\eqref{eq:program}. Substituting Theorem~\ref{thm:exact-threshold} and $P_{\rm disc}(2,d)=1-P_{\rm excl}(2,d)$ gives~\eqref{eq:weight}.
\end{proof}

To estimate the expectation value of an output observable of norm at most one, sample protocol $j$ with probability $|w_j|/W$ and multiply its measured value by $W\operatorname{sgn}(w_j)$. The estimate is unbiased, including for a reference-assisted input, and its second moment is bounded by $W^2$. The ideal channel is reconstructed at the level of expectation values.

For $N\ge3$, write $F=F_+$. The inverse depolarizing map used in the construction of Ref.~\cite[Supplement, Eqs.~(S49)--(S52)]{jing2026virtual} gives the upper bound
\[
 W_{\rm inv}=1+2(1-d^{-2})\frac{1-F}{F-d^{-2}}.
\]
The difference between that explicit bound and our achievable weight is
\[
 W_{\rm inv}-W_{\rm port}
 =\frac{2(1-F)^2}{d^2 F(F-d^{-2})}>0,
\]
since $d^{-2}<F<1$ for finite $N$~\cite{leditzky2022pgm,christandl2021asymptotic}. The improvement is $O_d(N^{-2})$ at fixed $d$.

\begin{table}[!tbp]
\caption{Signed weights for qubits. $W_{\rm port}$ combines standard PBT with symmetric exact exclusion (Theorem~\ref{thm:program}), $W_{\rm inv}$ is the bound from the inverse depolarizing map of Ref.~\cite{jing2026virtual}, and $W_{\rm rand}$ combines standard PBT with a uniformly random port.}
\label{tab:weights}
\centering
\setlength{\tabcolsep}{7pt}
\begin{tabular}{@{}rcccc@{}}
\toprule
$N$ & $F_e(N,2)$ & $W_{\rm port}$ & $W_{\rm inv}$ & $W_{\rm rand}$\\
\midrule
3 & 0.6250 & 2.200 & 2.500 & 3.000\\
4 & 0.7328 & 1.729 & 1.830 & 2.107\\
5 & 0.8039 & 1.488 & 1.531 & 1.708\\
6 & 0.8502 & 1.352 & 1.374 & 1.499\\
8 & 0.9013 & 1.219 & 1.227 & 1.303\\
10 & 0.9258 & 1.160 & 1.165 & 1.220\\
\bottomrule
\end{tabular}
\end{table}

How much does exact exclusion save? For $N\ge3$, replace $\mathcal D_0$ by a symmetric protocol of entanglement fidelity $0\le f<F$. Using Eq.~\eqref{eq:program} with $f$ in place of $F_-$ gives
\begin{align*}
 W(f)&=\frac{2-F-f}{F-f},\\
 W(f)-W_{\rm port}&=\frac{2f(1-F)}{F(F-f)}.
\end{align*}
Thus every $f>0$ incurs a strictly positive excess weight. The computational-basis strategy of Sec.~\ref{sec:introduction}, symmetrized as in Eq.~\eqref{eq:effect-average}, has $f=d^{-(N+1)}$ by Eq.~\eqref{eq:bridge}. Its excess weight is exponentially small at fixed $d$.

An even simpler alternative is to select a uniformly random port. The POVM $G_i=\I/N$ requires no interaction with the pairs and implements $\mathcal E\circ\mathcal D_{1/d^2}$, which outputs $\mathcal E(\I/d)$ for every input. Taking $f=d^{-2}$ gives
\begin{gather*}
 W_{\rm rand}=1+\frac{2(1-F)}{F-d^{-2}},\\
 \frac{W_{\rm port}-1}{W_{\rm rand}-1}=1-\frac{1}{d^2F}.
\end{gather*}
Replacing the random port by symmetric exact exclusion thus lowers the excess weight $W-1$ by a factor that tends to $1-d^{-2}$, which is $3/4$ for qubits. The price is the disturbance quantified in Sec.~\ref{sec:preservation}. Table~\ref{tab:weights} lists the three weights for qubits.

The converse in Theorem~\ref{thm:program} applies only to the specified port-selection protocols. More general processors may use joint decoding or different operations on the programs.

\subsection{Retained programs and sequential reuse}
\label{subsec:choi-and-reuse}

For the input of Sec.~\ref{sec:two-tests}, commuting the channel past the measurement gives the conditional state of the $N-1$ retained copies,
\[
 \tau_i(\mathcal E)=
 (\operatorname{id}\otimes\mathcal E^{\otimes(N-1)})(\tau_i),
\]
with unchanged outcome probabilities. For any L\"uders exclusion instrument $\mathcal L^G$, the conditional joint fidelity of the retained pairs, $\bra{\Phi_{\bar i}}\tau_i\ket{\Phi_{\bar i}}$, is independent of $i$ and equals $F_{\rm joint}(\mathcal L^G)$. By the Fuchs--van de Graaf inequality and contractivity~\cite{watrous2018},
\begin{equation}
 \tfrac12\|\tau_i(\mathcal E)-J(\mathcal E)^{\otimes(N-1)}\|_1
 \le\sqrt{1-F_{\rm joint}(\mathcal L^G)}.
 \label{eq:joint-reuse-bound}
\end{equation}
Thus replacing the retained resource by ideal copies changes any later event probability by at most $\sqrt{1-F_{\rm joint}}$, and any expectation value of an observable of norm at most one by at most twice this amount.

Equation~\eqref{eq:joint-reuse-bound} extends to any fresh input independent of the programs once we discard its reference and the selected output. For Bell resources the joint probability of outcome $i$ and success in the retained-pair test is linear in the input. Collective invariance of $\sqrt{G_i}$ and invariance of each Bell pair under conjugate rotations make this probability invariant under input rotations. It therefore equals its value on $\I/d$, as does $p_i$. Applying $\mathcal E$ to the retained halves contracts trace distance.

Return to the maximally entangled input of Sec.~\ref{sec:two-tests} and suppose that the programmed channel is unitary, with unitary operator $U$. The joint fidelity with the ideal product state is then unchanged. The conditional state of $RB_i$ has support orthogonal to the Choi vector $(\I\otimes U)\ket{\Phi_d}$~\cite{companionpbtresource,strelchuk2026power,anshu2026simple}. This orthogonality need not hold for a noisy channel.

Start with $N$ ideal Choi states. In round $j+1$, use a fresh $\ket{\Phi_d}_{CR}$ and an optimal L\"uders exclusion instrument on the $N-j$ remaining ports. Discard the input, reference and selected pair. Compare the retained state and record with those of a protocol that resets the remaining copies to ideal Choi states after each round. For $\ell\le N-2$ rounds,
\begin{equation}
 \frac12\|\rho_{\mathrm{actual}}^{(\ell)}-\rho_{\mathrm{reset}}^{(\ell)}\|_1
 \le\sum_{j=0}^{\ell-1}\sqrt{1-F_{\mathrm{opt}}^{(N-j,d)}}=O_d(\ell/\sqrt N),
 \label{eq:sequential-hybrid-bound}
\end{equation}
where the order estimate holds for $\ell=o(N)$ at fixed $d$. Compare protocols that reset the resource after each of the first $j$ and $j+1$ rounds, respectively. At the start of round $j+1$, both have identical ideal program states and classical record distributions. Equation~\eqref{eq:joint-reuse-bound} bounds the distance after this round. Contractivity and the triangle inequality give~\eqref{eq:sequential-hybrid-bound}~\cite{StudzinskiMozrzymasKopszak2022}. Thus $\ell=o(\sqrt N)$ gives vanishing distance for the retained state and record. The bound gives no independence guarantee for repeated estimates based on Eq.~\eqref{eq:program}.

\subsection{Exact exclusion in a second round}
\label{subsec:second-round}

Equation~\eqref{eq:sequential-hybrid-bound} controls the accumulated disturbance of the retained resource. Can a second measurement still achieve exactly zero Bell overlap? We return to the shared maximally entangled pairs of Sec.~\ref{sec:two-tests} and allow Alice to adapt her second measurement to the first outcome.

\begin{proposition}[Impossibility of exact reuse after L\"uders exclusion]
\label{prop:second-round}
Let $N\ge3$ and $d\ge2$. Start with the state in Eq.~\eqref{eq:preservation-initial-state}, writing $C_1R_1$ for the input and reference. In the first round Alice implements a symmetric exact POVM $G$ by the L\"uders rule. Retain only the outcome $i$ and the pairs $A_jB_j$ with $j\ne i$.

Supply a fresh maximally entangled pair $C_2R_2$. Alice measures $\bar A_i C_2$ and must announce a remaining port $j$. Bob simply selects $B_j$. For every $i$ and every such POVM, the conditional average Bell overlap $f_{2|i}$ is strictly positive. Here we average the overlap of $R_2B_j$ with $\Phi$ over the second outcome $j$ given $i$.
\end{proposition}

\begin{proof}
Fix $i$. Let $\theta_j$ be the marginal of $\tau_i$ on $\bar A_i B_j$, with $B_j$ relabeled as $C_2$. Write $M_j$ for the second POVM effects, which may depend on $i$. In the paired bases, for every vector $\ket x$,
\[
 (\bra{\Phi_d}_{R_2B_j}\otimes\I_{C_2})
 (\ket{\Phi_d}_{C_2R_2}\otimes\ket x_{B_j})
 =\frac1d\ket x_{C_2}.
\]
Thus the conditional average Bell overlap is
\begin{equation}
 f_{2|i}=\frac1{d^2}\sum_{j\ne i}\Tr(M_j\theta_j).
 \label{eq:second-overlap}
\end{equation}
Consequently, zero overlap would require exact exclusion of the states $\theta_j$. As in the proof of Theorem~\ref{thm:reference-first}, we rule this out by exhibiting a nonzero positive operator dominated by every $\theta_j$.

\emph{A nonzero matrix element.}
Use basis labels $0,\ldots,d-1$ and set $H_i=\sqrt{G_i}$. Invariance under $U^{\otimes N}\otimes\overline U$ for diagonal $U$ implies that $H_i$ commutes with each operator
\[
 D_a=\sum_{k=1}^N\ket a\bra a_{A_k}-\ket a\bra a_{C_1}.
\]
Let $\ket\Omega$ be the computational basis vector with all labels zero on $A_1\cdots A_N C_1$. Its joint eigenspace for the $D_a$ is spanned by $\ket\Omega$ and the vectors $\ket{e_{k,v}}$ with label $v\ne0$ on $A_k$ and $C_1$ and zero elsewhere. Permutations of the nonzero basis labels and of the spectator ports leave $H_i$ and $\ket\Omega$ invariant. Hence
\[
 H_i\ket\Omega=\eta_0\ket\Omega+\eta_1\sum_{v\ne0}\ket{e_{i,v}}
 +\eta_2\sum_{k\ne i}\sum_{v\ne0}\ket{e_{k,v}},
\]
with the same coefficients for every $i$ by port covariance.

On the first-round registers, exactness implies $\Pi_i H_i=H_i\Pi_i=0$, and
\[
 \Pi_i\ket\Omega=\frac1d\left(\ket\Omega+
 \sum_{v\ne0}\ket{e_{i,v}}\right).
\]
If $\eta_2=0$, then $\Pi_i H_i\ket\Omega=0$ gives $\eta_0+(d-1)\eta_1=0$. Thus $H_i\ket\Omega=\zeta(\I-\Pi_i)\ket\Omega$ with $\zeta=d\eta_0/(d-1)$. Applying $H_i$ again gives $G_i\ket\Omega=\zeta^2(\I-\Pi_i)\ket\Omega$. For fixed $k$ and $v\ne0$, only $\Pi_k\ket\Omega$ contributes to the $\ket{e_{k,v}}$ component. Completeness would imply
\[
 0=\sum_i\bra{e_{k,v}}G_i\ket\Omega=-\zeta^2/d.
\]
This forces $G_i\ket\Omega=0$ for all $i$, contradicting $\sum_iG_i=\I$. Hence $\eta_2\ne0$.

\emph{A common positive component.}
Since $p_i=1/N$, the normalized state after outcome $i$ and before discarding registers is
\[
 \ket{\Psi_i}=\sqrt{\frac{N}{d^{N+1}}}
 \sum_{x,y}\bra x H_i\ket y\,
 \ket x_{A_1\cdots A_N C_1}\ket y_{B_1\cdots B_N R_1}.
\]
In the partial trace defining $\theta_j$, consider the vector
\[
 \ket{v_j}=\left(
 \bra0_{A_i}\bra0_{C_1}\bra1_{R_1}
 \bigotimes_{k\ne j}\bra0_{B_k}
 \right)\ket{\Psi_i}.
\]
The partial trace is a sum of outer products. In particular, after relabeling $B_j$ as $C_2$, we have $\theta_j\succeq\ket{v_j}\bra{v_j}$. To evaluate $\ket{v_j}$, match the $D_a$ eigenvalues of $\ket x$ and $\ket y$ in the expansion of $\ket{\Psi_i}$. If $B_j$ had a label other than $1$, the $D_1$ eigenvalue of $\ket y$ would be $-1$. This is impossible for $\ket x$ since $C_1$ has label $0$. Hence $\ket y=\ket{e_{j,1}}$, and matching the remaining eigenvalues forces $\ket x=\ket\Omega$. As $\bra\Omega H_i\ket{e_{j,1}}=\overline{\eta_2}$, we obtain
\[
 \ket{v_j}=\sqrt{\frac{N}{d^{N+1}}}\,\overline{\eta_2}\,\ket w,
 \qquad \ket w=\ket0^{\otimes(N-1)}\ket1_{C_2}.
\]
The same vector occurs for every $j\ne i$. Therefore
\[
 \theta_j\succeq\frac{N|\eta_2|^2}{d^{N+1}}\ket w\bra w
 \qquad(j\ne i).
\]
Summing in Eq.~\eqref{eq:second-overlap} and using completeness gives
\[
 f_{2|i}\ge \frac{N|\eta_2|^2}{d^{N+3}}>0.\qedhere
\]
\end{proof}

The sampled measurement of Sec.~\ref{sec:sample-global} leaves $N-3$ pairs untouched. If $N\ge6$ and Alice remembers the triple, she can use three of these pairs for a second exact exclusion. If she forgets the triple, can she still exclude a port with certainty? The following result applies to every subset size in Sec.~\ref{subsec:subset}.

\begin{corollary}[Forgetting the sampled subset]
\label{cor:forgotten}
Use the inputs and shared pairs of Proposition~\ref{prop:second-round}. In the first round Alice chooses $D$ uniformly among all subsets of size $m$, $3\le m\le N$. She applies the L\"uders instrument of a fixed symmetric exact $m$-port POVM to $C_1$ and the ports in $D$. She announces $i\in D$ and discards the record of $D$ without further processing. If only $i$ and the remaining pairs are retained, then $f_{2|i}>0$ for every $i$ and every second measurement allowed in Proposition~\ref{prop:second-round}.
\end{corollary}

\begin{proof}
Each $i\in D$ occurs with probability $1/m$ given $D$. Conditional on $i$, the subset is therefore uniform among those containing $i$. For each $j\ne i$,
\[
 \Pr(j\in D\mid i)=\frac{m-1}{N-1}.
\]
Let $\theta_{j|D}$ denote $\theta_j$ conditioned also on $D$. If $j\in D$, the proof of Proposition~\ref{prop:second-round} on the $m$ measured ports gives a common positive component
\[
 c_m\ket{w_D}\bra{w_D},\qquad
 \ket{w_D}=\bigotimes_{k\in D\setminus\{i\}}\ket0_{A_k}\otimes\ket1_{C_2}
\]
on the measured subset after relabeling $B_j$ as $C_2$. Here $c_m=m|\eta_2^{(m)}|^2/d^{m+1}>0$ is the coefficient for the $m$-port instrument. Tracing out Bob's halves of the untouched pairs gives the independent factor $\I_{\bar D}/d^{N-m}$ on Alice's ports outside $D$. Using $\I_{\bar D}\succeq(\ket0\bra0)^{\otimes(N-m)}$ gives the same bound for all such $D$ and $j$,
\[
 \theta_{j|D}\succeq
 \frac{c_m}{d^{N-m}}\ket w\bra w,\qquad
 \ket w=\ket0^{\otimes(N-1)}\ket1_{C_2}.
\]
When the record of $D$ is discarded, $\theta_j$ is the average of $\theta_{j|D}$ over $D$ conditioned on $i$. Keeping only the terms with $j\in D$ gives
\[
 \theta_j\succeq\frac{m-1}{N-1}\frac{c_m}{d^{N-m}}\ket w\bra w.
\]
The same second POVM must be used for every $D$ compatible with $i$. Its completeness and Eq.~\eqref{eq:second-overlap} imply
\[
 f_{2|i}\ge\frac{m-1}{N-1}\frac{c_m}{d^{N-m+2}}>0.\qedhere
\]
\end{proof}

For qubits and $m=3$, the minimum of $f_{2|i}$ after discarding the record is of order $1/N$ (Appendix~\ref{app:forgotten}). Can a different first measurement permit two exact rounds without an extra record or a change in the leading term of the joint infidelity?

\begin{corollary}[Cost of a second exact round]
\label{cor:two-round}
Let $N\ge6$ and $d\ge2$. Use the inputs and shared pairs of Proposition~\ref{prop:second-round}. Bob selects the announced port in each round. The parties retain only the first outcome $i$ and the remaining pairs. Let $\varepsilon_2(N,d)$ be the minimum first-round joint infidelity over all exact instruments that permit a second exact round. That is, for each $i$ with $p_i>0$, Alice must be able to choose a POVM on $\bar A_i C_2$ with $f_{2|i}=0$. Then
\[
 1-F_{\rm opt}^{(N,d)}
 \le \varepsilon_2(N,d)
 \le 1-F_{\rm opt}^{(N-3,d)}.
\]
In particular, for fixed $d$,
\[
 \varepsilon_2(N,d)=\frac{1}{4(d^2-2)N}+O_d(N^{-2}).
\]
\end{corollary}

\begin{proof}
Dropping the second-round constraint gives the lower bound. For the upper bound, reserve three fixed ports and apply an optimal exact instrument to $C_1$ and the other $N-3$ ports. By Corollary~\ref{cor:subset}, the first-round joint infidelity is $1-F_{\rm opt}^{(N-3,d)}$. For every first outcome, the reserved pairs remain in their initial state and are uncorrelated with the other systems. Alice can therefore apply the three-port measurement of Theorem~\ref{thm:exact-threshold} to these ports and the fresh input $C_2$. Fixing the triple in advance breaks permutation symmetry on the full set of ports and requires no additional record.

The minimum is attained. The instruments and conditional POVMs range over compact sets in finite dimensions, and the objective is continuous. Requiring the joint probability of outcome $i$ and a successful second Bell test to vanish imposes a closed constraint for each $i$, including when $p_i=0$.

The expansion follows from Theorem~\ref{thm:all-d-loss} applied to both bounds and $(N-3)^{-1}=N^{-1}+O(N^{-2})$.
\end{proof}

\emph{Approximate reuse.}
Return to the first-round L\"uders exclusion instrument of Proposition~\ref{prop:second-round}. For $N\ge4$, choose a second POVM that would achieve exact exclusion on $N-1$ ideal pairs. For each $i$, the second protocol followed by the Bell test induces an effect $0\preceq T_i\preceq\I$ on the retained pairs, with $f_{2|i}=\Tr(T_i\tau_i)$. Since $\bra{\Phi_{\bar i}}T_i\ket{\Phi_{\bar i}}=0$, positivity gives $T_i\ket{\Phi_{\bar i}}=0$. Thus
\[
 T_i\preceq\I-\ket{\Phi_{\bar i}}\bra{\Phi_{\bar i}}.
\]
Since the retained pairs have the same joint fidelity for every $i$, Proposition~\ref{prop:second-round} gives
\[
 0<f_{2|i}\le 1-F_{\rm joint}(\mathcal L^G).
\]
For an optimal first-round L\"uders exclusion instrument, Theorem~\ref{thm:all-d-loss} gives an upper bound of $1/[4(d^2-2)N]+O_d(N^{-2})$.

\subsection{Standard PBT on the retained pairs}
\label{subsec:second-pbt}

Suppose that Alice and Bob want to teleport a new qubit after one round of exact exclusion. Does the global measurement still have an advantage if Alice knows which pairs the sampled measurement left untouched?

Let $n=N-1$. For a fresh input Alice uses the PGM designed for $n$ ideal pairs, with the projector onto the kernel divided equally among the outcomes. Bob keeps the announced port. By Eq.~\eqref{eq:second-overlap} the entanglement fidelity conditioned on the first outcome $i$ is
\begin{equation}
 F_2=\frac14\sum_{j\ne i}\Tr(M_j\theta_j),
 \label{eq:second-pbt}
\end{equation}
where $M_j$ are the PGM effects and $\theta_j$ are the marginals defined in the proof of Proposition~\ref{prop:second-round}. Our reference is the same protocol with $n$ fresh Bell pairs, of fidelity $F_e(n,2)$~\cite{ishizaka2009quantum}. After measuring a random triple, Alice can also use the PGM for the $n-2$ untouched pairs alone if she keeps a record of the triple. The PGM on all $n$ pairs needs no such record.

For global L\"uders exclusion, fixing $i,j$ leaves $N-2$ equivalent ports. In the singlet frame these contribute one collective spin coupled to $A_i,A_j,C_1,C_2$. At fixed spin and total $z$ component the matrices have dimension at most $16$. For the sampled protocol we treat affected and untouched ports separately (Appendix~\ref{app:sampled-reuse}). Dense calculations confirm the reduction for $G^{\mathrm U}$ through $N=8$ and the sampled protocol through $N=10$.

The global measurement for $G^{\mathrm U}$ and the one maximizing first-round joint fidelity give the same leading gain. After sampling a triple, the loss depends on which pairs Alice uses.

\begin{theorem}[Standard PBT after exact exclusion]
\label{thm:reuse-pbt}
Start with $N$ qubit Bell pairs and put $n=N-1$. In the second round Alice applies the PGM designed for the corresponding number of fresh Bell pairs. Bob selects the announced port. The following fidelities are independent of the first outcome. As $n\to\infty$, after the global L\"uders implementation of either $G^{\mathrm U}$ or the joint-fidelity maximizer of Theorem~\ref{thm:qubit-optimum},
\begin{equation}
 F_2-F_e(n,2)=\frac{3}{8n^2}+O(n^{-5/2}).
 \label{eq:gain-second}
\end{equation}
If Alice keeps the triple record after the sampled measurement of Sec.~\ref{sec:sample-global}, using only the $n-2$ untouched pairs gives
\begin{equation}
 F_e(n,2)-F_e(n-2,2)=\frac{3}{2n^2}+O(n^{-5/2}).
 \label{eq:cost-untouched}
\end{equation}
Using all $n$ retained pairs gives
\begin{equation}
 F_e(n,2)-F_2^{\rm all}=\frac{2(1-f)}{n}+O(n^{-2}),
 \label{eq:cost-sampled}
\end{equation}
where $f=7/16+5\sqrt3/64+\sqrt6/16$ is the individual Bell fidelity of each of the two retained pairs in the triple.
\end{theorem}

\begin{proof}[Proof idea]
For either global implementation the fidelity difference splits into two terms (Appendix~\ref{app:second-pbt}, Eq.~\eqref{eq:reuse-decomposition}). The change in the marginal on Alice's retained ports contributes $1/(2n^2)$ to leading order. The change in correlations with Bob's tested port contributes $-1/(8n^2)$. Their sum gives the gain in~\eqref{eq:gain-second}. A gain is possible because the product of Bell pairs is not the optimal resource for deterministic PBT~\cite{ishizaka2009quantum,mozrzymas2018optimal}.

After the sampled measurement, the PGM on all retained pairs assigns each of the two affected ports a leading contribution $f/n$ to the fidelity, compared with $1/n$ for an ideal port. Omitting these ports removes this loss and costs only the difference between the fidelities for $n$ and $n-2$ fresh pairs. Appendix~\ref{app:second-pbt} proves the expansions.
\end{proof}

In Ref.~\cite{kopszak2026recycling}, the entanglement fidelity
of two-step PBT measures the joint success of both Bell tests.
In our setting this fidelity vanishes by exact exclusion.
The gain in Eq.~\eqref{eq:gain-second} concerns the second
teleportation alone and shows that correlations introduced
by the first measurement can improve subsequent teleportation
even with the PGM designed for fresh Bell pairs.

\begin{table}[!tbp]
\caption{Second-round entanglement fidelity for qubits. Fresh uses $n=N-1$ Bell pairs. The two global measurements use $G^{\mathrm U}$ and the POVM maximizing first-round joint fidelity. After a sampled triple, Alice uses either the $n-2$ untouched pairs or all $n$ retained pairs. In every case she applies the PGM for the corresponding number of ideal pairs.}
\label{tab:second-round}
\centering
\small
\setlength{\tabcolsep}{2.15pt}
\begin{tabular}{@{}rccccc@{}}
\toprule
 & Fresh & \multicolumn{2}{c}{Global L\"uders} & \multicolumn{2}{c}{Sampled triple}\\
\cmidrule(lr){3-4}\cmidrule(lr){5-6}
$N$ & $n$ & $G^{\mathrm U}$ & $F_{\rm joint}$-optimal & Untouched & All\\
\midrule
5 & 0.732839 & 0.700360 & 0.697519 & 0.466506 & 0.598576\\
6 & 0.803860 & 0.787365 & 0.783876 & 0.625000 & 0.696340\\
8 & 0.880736 & 0.877855 & 0.875839 & 0.803860 & 0.806190\\
9 & 0.901259 & 0.900880 & 0.899638 & 0.850222 & 0.836808\\
10 & 0.915509 & 0.916365 & 0.915678 & 0.880736 & 0.858640\\
20 & 0.961857 & 0.962732 & 0.962785 & 0.957482 & 0.934478\\
50 & 0.984916 & 0.985063 & 0.985066 & 0.984283 & 0.973967\\
100 & 0.992480 & 0.992517 & 0.992518 & 0.992326 & 0.987003\\
400 & 0.998124 & 0.998126 & 0.998126 & 0.998114 & 0.996754\\
\bottomrule
\end{tabular}
\end{table}

\begin{figure*}[!tbp]
\centering
\includegraphics[width=\textwidth]{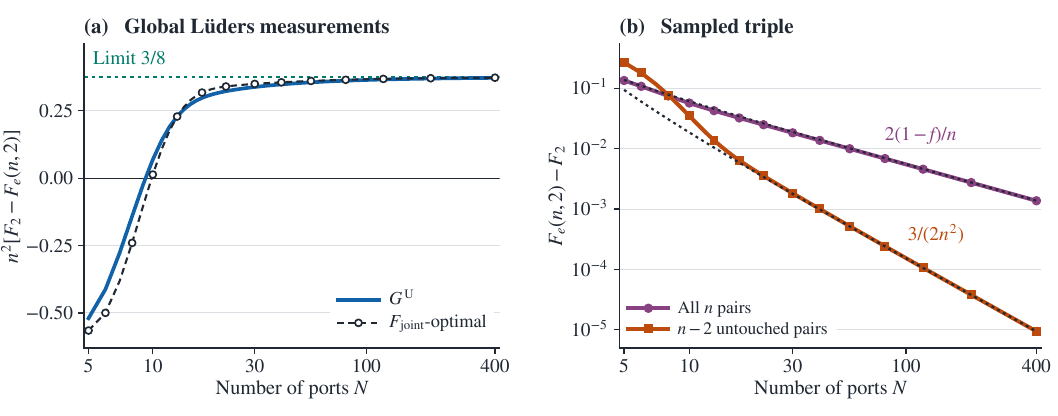}
\caption{Standard PBT after exact exclusion for qubits, with $n=N-1$ retained pairs. (a)~The gain over $n$ fresh Bell pairs, multiplied by $n^2$, approaches $3/8$ for both global instruments. (b)~After measuring a random triple, the loss relative to the same reference decays as $2(1-f)/n$ using all retained pairs and as $3/(2n^2)$ using only the untouched pairs. Dotted lines show the leading terms of Theorem~\ref{thm:reuse-pbt}.}
\label{fig:second-round}
\end{figure*}

\emph{Finite-$N$ behaviour.}
For every integer $5\le N\le400$, both global measurements outperformed both sampled strategies (Table~\ref{tab:second-round} and Fig.~\ref{fig:second-round}). Both fell below the fresh-pair reference for $5\le N\le9$ and exceeded it for $10\le N\le400$. Theorem~\ref{thm:reuse-pbt} establishes an eventual advantage without locating the crossover. At $N=5$, $G^{\mathrm U}$ gives higher $F_2$ than the first-round joint-fidelity maximizer.

After sampling a triple, using all retained pairs was better for $5\le N\le8$, and using only the untouched pairs was better for $9\le N\le400$. At $N=100$ the latter choice raises the fidelity from $0.987003$ to $0.992326$.

\section{Discussion}
\label{sec:discussion}

Three ports suffice for exact exclusion in every dimension. If Alice chooses her ports in advance, she must access all but $o(N)$ of them to attain the optimal leading coefficient of the joint infidelity. The family in Sec.~\ref{subsec:subset} connects these two regimes without changing the POVM. At one extreme Alice takes the square roots of the three-port effects before averaging the instruments. At the other she averages the effects first and then takes their square roots.

The preferred implementation depends on the next task. For standard qubit PBT the global implementation eventually outperforms even fresh Bell pairs. After sampling a triple, using only the untouched pairs reduces the loss from order $1/N$ to order $1/N^2$. For $N\ge6$, a record of the sampled triple allows Alice to achieve a second exact exclusion on three untouched pairs. With only the first label and the remaining pairs, the minimum second-round Bell overlap under port selection is of order $1/N$ for qubits (Corollary~\ref{cor:forgotten} and Appendix~\ref{app:forgotten}).

\emph{Circuit depth.}
At fixed $d$, can a circuit of constant depth acting on all ports attain the optimal $1/N$ scaling, with the gates and free classical processing of the Remark in Sec.~\ref{sec:exclusion}? A weaker guarantee follows by taking $m=\lfloor\log\log N\rfloor$ for large $N$. An optimal instrument on those ports has joint infidelity $O_d(1/m)$ and a unitary dilation on $O_d(m)$ qubits, with at most $\exp(O_d(m))$ elementary gates~\cite{barenco1995elementary}. This gives vanishing joint infidelity at polylogarithmic depth. Efficient circuits are known for the measurement of standard PBT~\cite{fei2023efficient,grinko2023gelfand,wills2024efficient}. The symmetric exact POVMs lie in the same algebra of partially transposed permutation operators, which suggests that these methods extend to the global L\"uders exclusion instrument. We leave the construction open.

\emph{Information and predictability.}
Two further properties of exact exclusion follow from short arguments. First, every exact exclusion POVM for~\eqref{eq:signals} with $N\ge3$ satisfies
\begin{equation}
 \max_i\|G_i\|_\infty
 \ge \frac1N\sum_{i=1}^N\|G_i\|_\infty
 \ge \frac{d}{(N-1)(d-1)}.
 \label{eq:universal-norm}
\end{equation}
To see this, fix a unit vector $\ket u$ and let $\ket v$ be the normalized sum of the vectors $\ket{\Phi_d}_{A_iC}\ket{u}^{\otimes(N-1)}_{\bar A_i}$, for which $\bra v\Pi_i\ket v=(N+d-1)/(Nd)$. Take the expectation of $\sum_iG_i=\I$ in $\ket v$ and use $G_i\preceq\|G_i\|_\infty(\I-\Pi_i)$. The left-hand side of~\eqref{eq:universal-norm} is the largest probability with which an observer who prepares the measured registers and retains a purification can predict the outcome. The bound is attained for qubits at every $N\ge3$, by the choice $b_r=2/(N-1)$ for all interior $r$ in Theorem~\ref{thm:seed-classification}, and for three ports in every dimension, by the effects of Appendix~\ref{app:sharp-coefficient}. Second, by Fano's inequality~\cite{cover2006} the outcome of an exact exclusion measurement carries at least $\log_2[N/(N-1)]$ bits about the hidden label~\cite{bae2026Enhanced}, with equality for permutation-covariant POVMs by Eq.~\eqref{eq:symmetric-statistics}. The pretty bad measurement~\cite{mcirvin2024pbm,mcirvin2025erratum}, which reports a uniformly chosen label different from the PGM outcome, has exclusion error $(1-\alpha_{N,d})/(N-1)>0$ for these states and is not exact for any $N\ge3$.

\emph{The cost of reuse.}
Reserving a triple for a second exact exclusion adds at most $O_d(N^{-2})$ to the first-round joint infidelity (Corollary~\ref{cor:two-round}). Is this strategy optimal at finite $N$? How much classical information about a sampled subset must Alice retain for a second exact exclusion? Could quantum memory help? Disjoint triples permit $\lfloor N/3\rfloor$ exact exclusions. How does the minimum disturbance grow with the number of required rounds? For standard PBT, does the gain of Theorem~\ref{thm:reuse-pbt} persist in higher dimensions? Can one improve it by optimizing the second measurement for the retained state?

\begin{acknowledgments}
C.R.\ and M.S.\ acknowledge support by the IRA Programme, project no.~FENG.02.01-IP.05-0006/23, financed by the FENG program 2021--2027, Priority FENG.02, Measure FENG.02.01, with the support of the FNP. S.S.\ acknowledges support from the Royal Society University Research Fellowship.
The source files include the numerical checks and figure data. See also our \hypertarget{github-repository}{\href{https://github.com/studzinskimg-afk/hidden-entangled-partner}{GitHub repository}}.
\end{acknowledgments}

\section*{AI Use Disclosure}
We used OpenAI Codex (GPT-5.6-Sol, GPT-6-Astra and GPT-6.3-Astra), Google Gemini Neon (Gemini~4 via Antigravity) and Anthropic Claude (Claude Fable~5.2) to revise the manuscript. We also used Codex and Claude to develop and check proofs, implement numerical routines and prepare plots. We checked the qubit joint fidelities against direct calculations for three to six ports. We take full responsibility for the manuscript.

\appendix

\section{Local exclusion protocols and impossibility results}
\label{app:local-exclusion}

\subsection{One-way communication from \texorpdfstring{$C$ to $A$}{C to A}}
\label{app:reference-first}
\begin{proof}[Proof of Theorem~\ref{thm:reference-first}]
Refining the measurement on $C$ into rank-one effects only helps the port holder, who may ignore extra classical detail. Write the refined effects on $C$ as $q_\alpha\ket{\chi_\alpha}\bra{\chi_\alpha}$ with unit vectors $\ket{\chi_\alpha}$, $q_\alpha\ge0$, $\sum_\alpha q_\alpha=d$, and let $(M_{i|\alpha})_{i=1}^N$ be the conditional POVM on $A$, so $G_i=\sum_\alpha q_\alpha M_{i|\alpha}\otimes\ket{\chi_\alpha}\bra{\chi_\alpha}$. Putting $R_\alpha=\ket{\overline{\chi_\alpha}}\bra{\overline{\chi_\alpha}}$ and contracting $C$ in $\Phi_{A_iC}$ gives, before multiplication by $q_\alpha$,
\begin{equation}
 \Tr_C\!\left[(\I_A\otimes\ket{\chi_\alpha}\bra{\chi_\alpha})\sigma_i\right]
 =\frac{R_{\alpha,A_i}\otimes\I_{\bar A_i}}{d^N}
 \succeq\frac{R_\alpha^{\otimes N}}{d^N},
 \label{eq:reference-first-common-part}
\end{equation}
since $\I_{\bar A_i}\succeq R_\alpha^{\otimes(N-1)}$. Summing this common lower bound using conditional completeness gives
\begin{equation}
 p_{\mathrm{err}}(G)
 \ge\frac{1}{Nd^N}\sum_\alpha q_\alpha\sum_{i=1}^N\Tr\!\left(M_{i|\alpha}R_\alpha^{\otimes N}\right)
 =\frac{1}{Nd^{N-1}}.
 \label{eq:reference-first-lower}
\end{equation}
To attain~\eqref{eq:reference-first-error}, measure $C$ and all $N$ ports in the computational basis. A mismatch rules out that port. With probability $d^{-(N-1)}$, all $N-1$ maximally mixed ports yield the same outcome as $C$. Conditioned on this event, $S$ remains uniformly distributed over $[N]$, and the exclusion error is $1/N$.
\end{proof}

\subsection{One-way exclusion with three qubit ports}

For a rank-one measurement on $C$, the state of the ports conditioned on the outcome and the hidden label $S$ is a product state. For communication in the reverse direction, consider $(N,d)=(3,2)$. The holder of the ports measures $A_1,A_2,A_3$ in the Pauli bases $X,Y,Z$, respectively, and sends the outcomes to the holder of $C$. For each of the eight equiprobable outcome strings, the three hypotheses $S=i$ give rise to three possible conditional pure states $\rho_i=(\I+r_i\cdot\boldsymbol\sigma)/2$ of $C$. Their unit Bloch vectors $r_1,r_2,r_3$ are mutually orthogonal. With mean $v=(r_1+r_2+r_3)/3$ ($\|v\|=1/\sqrt3$) and unit vectors $u_i=(r_i-v)/\sqrt{2/3}$ satisfying $\sum_i u_i=0$ and $r_i\cdot u_i=\sqrt{2/3}$, the trine POVM $E_i=(\I-u_i\cdot\boldsymbol\sigma)/3$ on $C$ achieves unconditional error
\begin{equation}
\begin{aligned}
 \frac13\sum_{i=1}^3\Tr(\rho_iE_i)
 &=\frac{1-\sqrt{2/3}}3\approx0.0612\\
 &<\frac1{12}=P_{\mathrm{excl}}^{C\to A}(3,2).
\end{aligned}
 \label{eq:ports-first-example}
\end{equation}

\subsection{Nonseparability for three qubit ports}
\label{app:nonseparability}

\begin{proof}[Proof of the qubit obstruction in Theorem~\ref{thm:local-classification}]
Rotate $C$ by $U_0$ as in Theorem~\ref{thm:exact-threshold}, writing $G_i$ and $\Pi_i$ for the conjugated operators. Let $P_0$ project onto the full spin-zero subspace of the four qubits, and put
\[
 W=\sum_{k=1}^3 \swap_{CA_k}+3P_0-2\I .
\]
In a separable decomposition of an exact $G_i$, each rank-one product term must lie in $\ker\Pi_i$ by~\eqref{eq:kernel-condition}. Symmetry of $CA_i$ forces the vector to have the form $\ket c_C\ket c_{A_i}\ket\phi_{A_jA_k}$. Apply a collective unitary mapping $\ket c$ to $\ket0$. This leaves $W$ invariant. Taking the partial matrix element of the sum of swaps in $\ket{00}_{CA_i}$ gives $\I+\ket0\bra0_{A_j}+\ket0\bra0_{A_k}$. The compression of $3P_0$ is $\ket{11}\bra{11}_{A_jA_k}$, since only the spin-zero combination of two triplets contributes, with amplitude $1/\sqrt3$ on $\ket{00}\ket{11}$. Thus
\[
 {}_{CA_i}\!\bra{00}W\ket{00}_{CA_i}=\ket{00}\bra{00}_{A_j A_k}\succeq0.
\]
Consequently $\Tr(WG_i)\ge0$ for every separable exact effect. Completeness would imply $\Tr W\ge0$, whereas $\Tr W=3\cdot8+3\cdot2-2\cdot16=-2$.
\end{proof}

\emph{Positive partial transpose.}
The effects $E_i=\Gamma^{-1}\Gamma_i$ of Theorem~\ref{thm:exact-threshold} have rational entries, since $X$ has eigenvalues $0,2,6$ and Eq.~\eqref{eq:three-port-normalization} gives $\Gamma^{-1}=(12\,\I+5X-X^2)/18$. Let $G_i^{\mathsf T_C}$ denote the partial transpose on $C$ of $G_i=T^\dagger E_iT$. Exact arithmetic shows that $x(x-1)(3x-1)(3x-2)$ annihilates $G_i^{\mathsf T_C}$ and that its first three power sums are $\Tr G_i^{\mathsf T_C}=16/3$, $\Tr(G_i^{\mathsf T_C})^2=4$ and $\Tr(G_i^{\mathsf T_C})^3=94/27$. Its eigenvalues are thus $1,\,1/3,\,2/3,\,0$ with multiplicities $3,5,1,7$, the same as those of $G_i$. In particular $G_i^{\mathsf T_C}\succeq0$, while $\Tr(WE_i)=\Tr W/3=-2/3$ for each $i$ by symmetry. This proves Theorem~\ref{thm:local-classification}(iii) for $(N,d)=(3,2)$. In all other cases a separable exact POVM exists, and separable effects are PPT.

\subsection{Exact protocols and their limitations}
The one-way protocols from $A$ to $C$ rest on the following construction.

\begin{table}[!tbp]
\caption{Averages of $\Tr(MV_\pi)$ over the permutations of each cycle type, for the projectors onto the vectors used in the one-way protocols and for their mixtures, with the target $d^{c-m}$ of Lemma~\ref{lem:twirl}. For a uniform superposition of words, $\Tr(MV_\pi)$ is the fraction of words that $\pi$ maps back into the set.}
\label{tab:moments}
\centering
\setlength{\tabcolsep}{4pt}
\begin{tabular}{@{}lccccc@{}}
\toprule
Four qubit ports & $1^4$ & $2\,1^2$ & $2^2$ & $3\,1$ & $4$\\
\midrule
$\ket{01}(\ket{01}+\ket{10})/\sqrt2$ & 1 & 1/2 & 1/3 & 1/4 & 1/6\\
$\ket{0100}$ & 1 & 1/2 & 0 & 1/4 & 0\\
Weights $3/4$, $1/4$ & 1 & 1/2 & 1/4 & 1/4 & 1/8\\
Target $2^{c-4}$ & 1 & 1/2 & 1/4 & 1/4 & 1/8\\
\midrule
Three ports, $d\ge4$ & $1^3$ & $2\,1$ & $3$ & & \\
\midrule
$\ket{100}$ & 1 & 1/3 & 0 & & \\
$(\ket{120}+\ket{201})/\sqrt2$ & 1 & 0 & 1/2 & & \\
$\ket{120}$ & 1 & 0 & 0 & & \\
Weights $3/d$, $2/d^2$, rest & 1 & $1/d$ & $1/d^2$ & & \\
Target $d^{c-3}$ & 1 & $1/d$ & $1/d^2$ & & \\
\bottomrule
\end{tabular}
\end{table}

\begin{lemma}[Twirling a port operator]
\label{lem:twirl}
Let $M$ be a positive operator of unit trace on $m$ ports of dimension $d$, and let $\overline M=(m!)^{-1}\sum_\pi V_\pi MV_\pi^\dagger$ be its average over port permutations. Suppose that for each cycle type the average of $\Tr(MV_\pi)$ over the permutations of that type equals $d^{c-m}$, where $c$ is the number of cycles. Then
\[
 \int U^{\otimes m}\,\overline M\,U^{\dagger\otimes m}\,dU=\frac{\I}{d^m},
\]
and there are finitely many unitaries $U_k$ and weights $w_k>0$ with $\sum_kw_k\,U_k^{\otimes m}\,\overline M\,U_k^{\dagger\otimes m}=\I/d^m$.
\end{lemma}

\begin{proof}
By Schur--Weyl duality the integral lies in the span of the permutation operators. Its Hilbert--Schmidt inner product with $V_\pi$ is $\Tr(V_\pi^\dagger\overline M)$, which is the average of $\Tr(MV_\sigma)$ over the cycle type of $\pi$. By assumption this equals $d^{c(\pi)-m}=\Tr(V_\pi^\dagger)/d^m$, the inner product of $\I/d^m$ with $V_\pi$. The difference between the integral and $\I/d^m$ lies in the span of the permutations and is orthogonal to each of them, so it vanishes. The integral belongs to the convex hull of the compact orbit of $\overline M$, and Carath\'eodory's theorem gives a finite convex combination.
\end{proof}

\begin{proof}[Completion of the proof of Theorem~\ref{thm:local-classification}]
In this proof we number ports and basis symbols from zero. A word is a string of computational-basis labels, one for each port. For positive operators $H$ on the ports and $E$ on $C$, contraction with the Bell pair gives
\begin{equation}
 \Tr[(H\otimes E)\sigma_i]=d^{-N}\Tr[H(E^{\mathsf T})_{A_i}],
 \label{eq:local-contraction}
\end{equation}
with identities on the other ports understood. Thus, if the support of $H$ is orthogonal to $U\ket c$ on port $i$, the outcome $\overline U\ket c$ at $C$ rules out port $i$ with zero error.

\emph{Constructing the port measurement.}
Let $M$ satisfy the condition of Lemma~\ref{lem:twirl}. The operators $d^m w_k\,U_k^{\otimes m}V_\pi MV_\pi^\dagger U_k^{\dagger\otimes m}/m!$ then form a POVM on the ports with outcomes $(k,\pi)$. The holder of the ports sends $k$ and $\pi$ to the holder of $C$, who measures $C$ in the basis conjugate to the rotated one. Table~\ref{tab:moments} lists the moments of the operators used below.

\emph{Four qubit ports.}
Average the projectors onto the following vectors over permutations and collective rotations, with respective weights $3/4$ and $1/4$,
\[
 \ket{01}\otimes\frac{\ket{01}+\ket{10}}{\sqrt2},
 \qquad \ket{0100}.
\]
By Table~\ref{tab:moments} the mixture meets the condition of Lemma~\ref{lem:twirl}. Before relabeling, the first two ports carry $U\ket0$ and $U\ket1$. The holder of $C$ announces the index of the port whose symbol differs from the measurement outcome, accounting for the permutation.

For $d>2$, embed this port POVM in each coordinate plane $\{a,b\}$ with weight $1/(d-1)$. The sum of the effects is $\sum_{a<b}\Lambda_{ab}^{\otimes4}/(d-1)$, with $\Lambda_{ab}$ as in~\eqref{eq:coordinate-plane}. Its diagonal entries on words containing one, exactly two, or at least three distinct symbols are $1$, $1/(d-1)$, or $0$, respectively. Complete the POVM with the missing diagonal weights on individual nonconstant words. For a computational-basis outcome, the holder of the ports sends the word to the holder of $C$, who measures $C$ in that basis and announces an index at which the word differs from the outcome. For an outcome associated with a coordinate plane, the message specifies the indices $\{a,b\}$, the rotation within the plane and the port permutation. The holder of $C$ follows the qubit protocol for outcomes in the plane and may exclude either marked port for an outcome outside it. For $N>4$, it suffices to apply this protocol to four ports and restrict the output to their indices.

\emph{Three ports, $d\ge4$.}
Use the same averaging procedure on
\[
 \ket{100},\qquad \frac{\ket{120}+\ket{201}}{\sqrt2},
 \qquad \ket{120}
\]
with weights $3/d$, $2/d^2$, $1-3/d-2/d^2$. These are nonnegative for $d\ge4$, and the mixture has the required moments (Table~\ref{tab:moments}). Each word avoids symbol $i$ at position $i$. For an outcome $i<3$, the holder of $C$ announces the index of the corresponding port after relabeling. Any other outcome permits exclusion of any port.

\emph{Obstruction to $A\to C$ for three ports.}
For a port effect $H$ and conditional POVM on $C$ $(E_i)_{i=0}^2$, exactness and Eq.~\eqref{eq:local-contraction} imply $\supp H\subseteq\bigotimes_i\ker E_i^{\mathsf T}$. Apply the same isometry $Vx=\sum_i\ket i\otimes\sqrt{E_i^{\mathsf T}}x$ to each port. Only label strings $x$ satisfying $x_i\ne i$ for all $i$ occur in $V^{\otimes3}(\supp H)$. Let $B$ project onto these allowed words, leaving the residual registers unrestricted, and $P$ onto the symmetric subspace of the three enlarged sites.

In a symmetric vector, label probabilities are equal within each permutation orbit. For words with one, two or three distinct labels, the allowed fractions are $0$, $1/3$ and $2/6$, respectively. Thus $PBP\preceq P/3$ and $\|PB\|_\infty^2=\|BP\|_\infty^2\le1/3$. Since $V^{\otimes3}$ intertwines permutations, the original symmetric projector satisfies $\Tr(P_{\rm sym}H)\le\Tr H/3$. Summing over the port POVM requires $\binom{d+2}{3}/d^3\le1/3$, which fails for $d=2,3$. In both cases the one-way minimum is strictly positive. Indeed, for $H\ne0$ the pairs of normalized effect $H/\Tr H$ and conditional error range over a compact set as the normalized effect and POVM on $C$ vary. The convex hull of this set is compact. An error $e$ is attainable if and only if $(\I/d^3,e)$ belongs to this convex hull. Each nonzero effect $H$ contributes with weight $\Tr H/d^3$.

\emph{Two-way protocol for three qutrit ports.}
After receiving the outcome $c$ from the holder of $C$, the holder of the ports chooses the corresponding refinement of the initial measurement. On the six words permuting $012$ define $M$ with diagonal $1/6$ and entries $1/18$ or $1/54$ for words differing by a transposition or a three-cycle. Set it to zero elsewhere. For each symbol $c$, write $M=\sum_j R_{c,j}$, where $R_{c,j}(x,y)=0$ if $x_j=c$ or $y_j=c$, and otherwise
\begin{equation}
 R_{c,j}(x,y)=\frac1{12}
 \left(\frac23\right)^{[x^{-1}(c)\ne y^{-1}(c)]}
 \left(\frac13\right)^{[x_j\ne y_j]} .
 \label{eq:qutrit-refinement}
\end{equation}
Here $x^{-1}(c)$ denotes the position of $c$ and brackets denote indicators. Indexing the four allowed words by this position and $x_j$ gives a tensor product of two positive $2\times2$ correlation matrices with off-diagonals $2/3$ and $1/3$, divided by $12$. Two terms contribute when $c$ stays fixed and one when it moves, giving the stated diagonal and off-diagonal entries of $M$.

Thus $M\succeq0$ and its permutation moments are $1,1/3,1/9$. As $M$ is invariant under port permutations, Lemma~\ref{lem:twirl} gives $\sum_m w_m W_m M W_m^\dagger=\I/27$ with $W_m=U_m^{\otimes3}$. The port holder applies the instrument with Kraus operators $\sqrt{27w_m}\sqrt M W_m^\dagger$ and sends $m$. The holder of $C$ measures in the conjugate basis and returns $c$. The port holder reports $j$ using the effects $M^{-1/2}R_{c,j}M^{-1/2}$ on $\supp M$, completed arbitrarily off it. The net port effect $27w_m W_m R_{c,j}W_m^\dagger$ is orthogonal to $U_m\ket c$ on port $j$, so Eq.~\eqref{eq:local-contraction} gives zero error. Together with the nonseparability proof at $(N,d)=(3,2)$ in Appendix~\ref{app:nonseparability}, Theorem~\ref{thm:exact-threshold}, and the separability of LOCC effects, this proves the classification.
\end{proof}

\section{Minimum exclusion error for general bipartite pure states}
\label{app:pure-and-luders}

\begin{proof}[Proof of Theorem~\ref{thm:pure-schmidt}]
For $N=2$, the support bases $\ket{u_x(\psi)}=\sum_a\sqrt{\lambda_a}\ket{a,x,a}$ and $\ket{v_x(\psi)}=\sum_a\sqrt{\lambda_a}\ket{x,a,a}$ satisfy $\langle u_x(\psi)|v_y(\psi)\rangle=\delta_{xy}\lambda_x$, so $\Pi_1(\psi)-\Pi_2(\psi)$ splits into orthogonal blocks of trace norm $2\sqrt{1-\lambda_a^2}$, giving the first line of~\eqref{eq:pure-schmidt-error} via Helstrom's formula~\cite{helstrom1976quantum}.

For $N\ge3$, put $\ket{w_a}=\ket a^{\otimes N}\ket a_C$, and let $\ket{e_{i,b}^{(a)}}$ ($b\ne a$) carry label $b$ on $A_i,C$ and $a$ on every other port. Define $\mathcal V_a=\operatorname{span}(\{\ket{w_a}\}\cup\{\ket{e_{i,b}^{(a)}}:i\in[N],\,b\ne a\})$ and $\mathcal V_\perp=(\bigoplus_a\mathcal V_a)^\perp$. The subspaces $\mathcal V_a$ are mutually orthogonal because any basis vector in $\mathcal V_a$ has at least $N-1$ ports labeled $a$ and $2(N-1)>N$. Setting $\ket{\alpha_i^{(a)}}=\sqrt{\lambda_a}\ket{w_a}+\sum_{b\ne a}\sqrt{\lambda_b}\ket{e_{i,b}^{(a)}}$, direct action shows $\mathcal V_a$ (and hence $\mathcal V_\perp$) is invariant under every $\Pi_i(\psi)$, with
\[
 \Pi_i(\psi)|_{\mathcal V_a}=\ket{\alpha_i^{(a)}}\bra{\alpha_i^{(a)}},
 \qquad \langle\alpha_i^{(a)}|\alpha_j^{(a)}\rangle=\lambda_a\quad(i\ne j).
\]
Since all signal projectors are block diagonal, discarding the off-diagonal blocks of each POVM effect preserves positivity, completeness and the error. We can therefore optimize each block separately.

On $\mathcal V_a$ with $x=\lambda_a<1$ (omitting superscript $a$), the Gram matrix allows $\ket{\alpha_i}=\sqrt p\ket u+\sqrt q\ket{t_i}$ on $L=\operatorname{span}\{\ket{\alpha_i}\}$, where $p=[1+(N-1)x]/N$, $q=(N-1)(1-x)/N$, $\ket u=\sum_i\ket{\alpha_i}/\sqrt{N[1+(N-1)x]}$, and unit vectors $\ket{t_i}\perp\ket u$ satisfy $\sum_i\ket{t_i}=0$ and $\sum_i\ket{t_i}\bra{t_i}=\frac{N}{N-1}P_T$ ($T=L\cap\{\ket u\}^\perp$). Averaging a block POVM over label permutations yields covariant effects $E_i$ with $\bra uE_i\ket u=1/N$, $0\le b=\bra{t_i}E_i\ket{t_i}\le\Tr(P_TE_i)=(N-1)/N$, and $|\bra uE_i\ket{t_i}|\le\sqrt{b/N}$, whence
\[
 \sum_i\bra{\alpha_i}E_i\ket{\alpha_i}\ge N\left(\sqrt{\frac pN}-\sqrt{qb}\right)^2.
\]
Equality is attained for any $b\in[0,(N-1)/N]$ by $E_i=\ket{v_i}\bra{v_i}+c(P_T-\ket{t_i}\bra{t_i})$ with $\ket{v_i}=\ket u/\sqrt N-\sqrt b\ket{t_i}$ and $c=[(N-1)/N-b]/(N-2)$. Minimizing over $b$ gives zero error iff $p\le(N-1)q$, i.e., $x\le(N-2)/(N-1)$, and otherwise $b=(N-1)/N$ gives $N^{-1}[\sqrt{1+(N-1)x}-(N-1)\sqrt{1-x}]^2$~\cite{johnston2025tight}. This expression also holds at $x=1$, where the signal vectors in this block coincide and the unnormalized sum of the error contributions equals $1$. Completing $\mathcal V_a\ominus L$ uniformly adds no error, and $\lambda_1+\lambda_2\le1\le2(N-2)/(N-1)$ ensures at most one block can have positive error.

On $\mathcal V_\perp$, every Schmidt-basis vector $\ket{\mathbf x,c}$ has nonempty mismatch set $M(\mathbf x,c)=\{j:x_j\ne c\}$ and lies in $\ker\Pi_i(\psi)$ for every $i\in M(\mathbf x,c)$. Define $G_i^\perp$ diagonally in this basis, assigning weight $1/|M(\mathbf x,c)|$ if $i\in M(\mathbf x,c)$ and zero otherwise. The weights sum to one on each vector and give zero error. Dividing the sum of the block contributions by $Nd^{N-1}$ proves~\eqref{eq:pure-schmidt-error}.
\end{proof}

\section{Bounds on joint infidelity}
\label{app:universal-bounds}

\subsection{Lower bounds for all instruments}

\begin{proof}[Proof of the lower bounds in Theorem~\ref{thm:all-d-loss}]
By Theorem~\ref{thm:instrument-optimality}, it suffices to consider L\"uders exclusion instruments. Put $n=N-1$, $Q=\I-\Pi_1$, $D_0=\Tr Q=(d^2-1)d^{N-1}$, $p=1/(d^2-1)$, $b=1-p$, $X=[N(d^2-1)/d^2]G_1$, and $\mathbb E_0[H]=D_0^{-1}\Tr_{Q\mathcal H}H$, viewing all operators on $Q\mathcal H$ (where $Q$ is the identity). Covariance gives $\mathbb E_0[X]=1$ and Eq.~\eqref{eq:instrument-reduction-all-d} gives $F=(\mathbb E_0[\sqrt X])^2$.

For $j=2,\ldots,N$, define
\begin{equation}
 \widehat P_j=\frac{d^2}{d^2-1}Q\Pi_jQ,
 \qquad T_j=\widehat P_j-pQ,
 \qquad Z=\sum_{j=2}^NT_j.
 \label{eq:loss-centered-operators}
\end{equation}
From $\Pi_j\Pi_1\Pi_j=d^{-2}\Pi_j$, each $\widehat P_j$ is a projection of rank $d^{N-1}$, giving $\mathbb E_0[T_j]=0$, $\mathbb E_0[T_j^2]=pb$, $\|T_j\|_\infty\le b$ (as $p\le1/3$), and the partial trace identities $\Tr_{A_j}\widehat P_j=dpQ$, $\Tr_{A_j}T_j=0$. For $j\ne k$, $T_k$ acts trivially on $A_j$, so $\mathbb E_0[T_jT_k]=0$. Completeness, covariance, and $G_j\Pi_j=0$ give $(N-1)\Tr(G_1\Pi_j)=\Tr\Pi_j=d^{N-1}$ for $j>1$, whence
\begin{equation}
\begin{gathered}
 \mathbb E_0[Z]=0,\qquad \mathbb E_0[Z^2]=npb,\\
 \mathbb E_0[XT_j]=\frac pn,\qquad \mathbb E_0[XZ]=p.
\end{gathered}
 \label{eq:loss-basic-moments}
\end{equation}
Thus $\mathbb E_0[(X-Q)^2]\ge\mathbb E_0[XZ]^2/\mathbb E_0[Z^2]=1/\kappa$. Since $\|Z\|_\infty\le nb$, $B=Q-tZ\succ0$ for $0<t<1/(nb)$. Applying Hilbert--Schmidt Cauchy--Schwarz to $\sqrt X\sqrt B$ and $B^{-1/2}$ on $Q\mathcal H$ gives
\begin{equation}
 F\le\mathbb E_0[XB]\,\mathbb E_0[B^{-1}]
 =(1-tp)\mathbb E_0[(Q-tZ)^{-1}].
 \label{eq:loss-weighted-cauchy}
\end{equation}
Setting $t=r/(nb)$ ($0<r<1$, $\kappa=nb/p$) and using $(Q-tZ)^{-1}=Q+tZ+t^2Z^2(Q-tZ)^{-1}$ gives $\mathbb E_0[(Q-tZ)^{-1}]\le1+r^2/[(1-r)\kappa]$, so $1-F\ge r(1-2r)/[(1-r)\kappa]+r^3/[(1-r)\kappa^2]$. Choosing $r=1/3$ proves the first bound in~\eqref{eq:all-d-loss-finite}.

For the asymptotic constant, any product of $T_j$'s in which some spectator index appears once has zero trace because $\Tr_{A_j}T_j=0$, giving $\mathbb E_0[Z^3]=npb(1-2p)$ and $0\le\mathbb E_0[Z^4]\le(3n^2-2n)b^4$. Taking $t=1/(2nb)$ ($\|tZ\|_\infty\le1/2$) in
\begin{align*}
 \mathbb E_0[(Q-tZ)^{-1}]
 &=1+t^2\mathbb E_0[Z^2]+t^3\mathbb E_0[Z^3]\\
 &\quad+t^4\mathbb E_0[Z^4(Q-tZ)^{-1}]
\end{align*}
bounds the quartic remainder by $2t^4\mathbb E_0[Z^4]$, yielding $\mathbb E_0[(Q-tZ)^{-1}]\le1+1/(4\kappa)+A_d/n^2$ with $A_d=\frac{p(1-2p)}{8(1-p)^2}+\frac38=\frac38+\frac{d^2-3}{8(d^2-2)^2}$. Substituting into~\eqref{eq:loss-weighted-cauchy} with $1-tp=1-1/(2\kappa)$ gives
\begin{equation}
 1-F\ge\frac{1}{4(N-1)(d^2-2)}-\frac{A_d}{(N-1)^2},
 \label{eq:loss-explicit-asymptotic-bound}
\end{equation}
which is the second bound in~\eqref{eq:all-d-loss-finite} and proves the asymptotic lower bound in~\eqref{eq:all-d-loss-asymptotic}.
\end{proof}

\subsection{Attaining the leading coefficient in every dimension}
\label{app:sharp-coefficient}

\begin{proof}[Proof of the upper bound in Theorem~\ref{thm:all-d-loss}]
We keep the notation of the lower bound. To attain the variance bound to first order, we want $X-Q$ to have leading term $Z/(nb)$. We obtain this term by averaging a symmetric three-port POVM $H$ whose first effect satisfies
\begin{equation}
 \mathcal E_3(H_1/\mu)=Q+\frac{T_2}{2b},
 \qquad \mu=\frac{d^2}{3(d^2-1)},
 \label{eq:three-port-marginal}
\end{equation}
where $\mathcal E_j=d^{-1}\Tr_{A_j}$ and identities on unused registers are implicit. The choice of $H_1$ on the common kernel of the signals matters for this marginal.

\emph{Three-port construction.}
Write $\swap_{ij}$ for the swap of ports $i,j$. For $t=\pm1$ let $V_t$ be the two-port swap eigenspace of sign $t$ and dimension $D_t=d(d+t)/2$. For each cyclic ordering $(i,j,k)$ of $(1,2,3)$ define the isometry
\[
 K_i^t\phi=\ket{\Phi_d}_{A_i C}\otimes\phi_{A_j A_k},
 \qquad \phi\in V_t .
\]
Bell contraction gives $(K_i^t)^\dagger K_\ell^t=(t/d)\I$ for $i\ne\ell$, with zero cross terms between different signs. Write $\mathcal C_t=\sum_i\operatorname{im}K_i^t$. The collective unitaries act on $V_t$ identically for all $i$. Permutations act on the index $i$ by the permutation representation for $t=1$ and its sign twist for $t=-1$, owing to the cyclic ordering of the spectators.

Suppress $t$ on the $K_i$ and set
\[
 r_t=\frac{1+2t/d}{3},\qquad
 M_t=\frac{K_2-K_3}{\sqrt{2(1-t/d)}} .
\]
For $r_t>0$ also define
\[
 U_t=\frac{K_1+K_2+K_3}{3\sqrt{r_t}},\qquad
 L_t=\frac{U_t-\sqrt{r_t}K_1}{\sqrt{1-r_t}} .
\]
In this case the isometries $K_1,L_t,M_t$ have mutually orthogonal ranges that span $\mathcal C_t$. On these ranges $\swap_{23}$ acts with eigenvalues $t,t,-t$, respectively. On $\mathcal C_t$ take
\[
 H_1=a_tL_tL_t^\dagger+(1-a_t)M_tM_t^\dagger,
 \quad a_t=\frac{d}{2(d-t)} .
\]
This positive effect commutes with $\swap_{23}$ and annihilates the range of $K_1$. Its compression to the range of $U_t$ satisfies
\[
 U_t^\dagger H_1 U_t=a_t(1-r_t)\I_{V_t}=\tfrac13\I_{V_t}.
\]
The trace of $H_1$ on the remaining two-dimensional irreducible representation is $2/3$ per copy. Thus its permutation average is $\I/3$. When $d=2,t=-1$, the sum of the $K_i$ vanishes. Omit $U_t,L_t$ and use just $(2/3)M_tM_t^\dagger$ on the two-dimensional $\mathcal C_-$. Its average is again $\I/3$.

On $\mathcal D=(\mathcal C_+\oplus\mathcal C_-)^\perp=\bigcap_i\ker\Pi_i$ put
\begin{align*}
 Z_*&=\swap_{23}-(\swap_{12}+\swap_{13}+\swap_{23})/3,\\
 H_1&=\I/3-\delta Z_*,
 \qquad \delta=\frac1{d(d^2-1)(d^2-2)}.
\end{align*}
The permutation average of $Z_*$ is zero. It vanishes on the trivial and sign representations and equals $\swap_{23}$ on the standard representation, where the sum of transpositions vanishes. Thus $H_1$ is positive and its three relabelings sum to $\I$ on the whole space. They give a symmetric exact POVM. Moreover $\|H_1\|_\infty=a_+=d/[2(d-1)]$, since $1-a_-\le a_+$ and $1/3+\delta\le a_+$. Hence the bound~\eqref{eq:universal-norm} is attained for three ports in every dimension.

\emph{Checking the marginal.}
All traces below include the four registers, with $\mathcal E_3$ outputs tensored back with $\I_{A_3}$. Both sides of~\eqref{eq:three-port-marginal} are supported on $Q$ and invariant under $U\otimes U\otimes\overline U$ on $A_1A_2C$. Partial transposition on $C$ maps the invariant space to the commutant of $U^{\otimes3}$. By Schur--Weyl duality, transposing the permutations back gives the span of $\I,\swap_{12},\Pi_1,\Pi_2,\Pi_1\Pi_2,\Pi_2\Pi_1$. Compression by $Q$ leaves only $Q,Q\swap_{12}Q,Q\Pi_2Q$. It therefore suffices to match traces against $\I,\Pi_2,\swap_{12}$.

Completeness, covariance and exactness give $\Tr H_1=d^4/3$ and $\Tr(H_1\Pi_2)=d^2/2$. For $D=H_1-\I/3$, the above swap signs give
\begin{align*}
 \sum_t\Tr_{\mathcal C_t}(D\swap_{23})
 &=\sum_t tD_t(2a_t-4/3)\\
 &=\frac{2d(d^2+2)}{3(d^2-1)} .
\end{align*}
The exceptional $d=2,t=-1$ block contributes $2/3$, as in this formula. Counting permutation cycles gives $\Tr(Z_*\swap_{23})=2(d^4-d^2)/3$. Each $\mathcal C_t$ contributes $2D_t$ from its standard representation, leaving $2d^2(d^2-4)/3$ on $\mathcal D$. Subtracting $\delta$ times this last trace gives
\[
 \Tr(D\swap_{23})=\frac{2d^3}{3(d^2-2)}=-2\Tr(D\swap_{12}),
\]
where the last equality uses spectator symmetry and the zero permutation average of $D$. For comparison, expanding~\eqref{eq:loss-centered-operators} using $\Pi_1\Pi_2\Pi_1=d^{-2}\Pi_1$ and $\Tr(\Pi_1 \swap_{12})=d$ gives
\[
 \begin{array}{c|ccc}
 L & \Tr L & \Tr(L\Pi_2) & \Tr(L\swap_{12})\\ \hline
 Q & d^2(d^2-1) & d^2-1 & d^3-d\\
 T_2 & 0 & d^2-2 & -2d
 \end{array}
\]
so $\mu(Q+T_2/(2b))$ has the three required traces. This proves~\eqref{eq:three-port-marginal}.

\emph{Averaging and joint fidelity.}
Average these effects as in~\eqref{eq:three-port-subsampling} and perform the global L\"uders measurement. For $2\le j<k\le N$ set
\[
 D_{jk}=\frac{H_1^{\{1,j,k\}}}{\mu}-Q-\frac{T_j+T_k}{2b}.
\]
Equation~\eqref{eq:three-port-marginal} and $\mathcal E_jT_j=0$ give $\mathcal E_jD_{jk}=\mathcal E_kD_{jk}=0$. Since each spectator occurs in $n-1$ pairs,
\[
 Y=X-Q=\frac{Z}{nb}+\binom n2^{-1}\sum_{2\le j<k\le N}D_{jk}.
\]
In an ordered product of $T_j$ and $D_{jk}$, the trace vanishes if any spectator index occurs once, by partial tracing that register. Hence only identical index sets contribute to the second moment. All factors have bounded norm at fixed $d$, so~\eqref{eq:loss-basic-moments} gives
\[
 \mathbb E_0[Y^2]=\frac{p}{nb}+O_d(n^{-2}).
\]
A term with $\ell$ single-index and $m$ two-index factors has coefficient $O(n^{-\ell-2m})$. For its trace to be nonzero, the term can contain at most $\lfloor(\ell+2m)/2\rfloor$ distinct indices. Summing gives $\mathbb E_0[Y^3],\mathbb E_0[Y^4]=O_d(n^{-2})$.

Since $X$ is an average of effects divided by $\mu$, its spectrum lies in $[0,1/\mu]$. On $-1\le y\le1/\mu-1$,
\[
 \sqrt{1+y}=1+y/2-y^2/8+y^3/16+O_d(y^4)
\]
uniformly, as the remainder divided by $y^4$ extends continuously at zero and is finite at $-1$. Using $\mathbb E_0[Y]=0$ in~\eqref{eq:instrument-reduction-all-d} yields
\[
 1-F=\frac{1}{4n(d^2-2)}+O_d(n^{-2}),
\]
matching~\eqref{eq:loss-explicit-asymptotic-bound}. For $d=2$ the three-port POVM is the unique symmetric POVM achieving exact exclusion by Theorem~\ref{thm:seed-classification}, so this argument applies directly to $G^{\mathrm U}$.
\end{proof}

\section{Completeness of the symmetric qubit measurements}
\label{app:orbit-coefficients}

This appendix proves Theorem~\ref{thm:seed-classification}, the ratio identities behind~\eqref{eq:harmonic-root-optimality}, and the parameters~\eqref{eq:u-stat-br} of $G^{\mathrm U}$, working in the singlet frame with the projectors $P_+^{(r)},P_0^{(r)},P_-^{(r)}$ of Sec.~\ref{sec:seed-classification}.

The spectator space decomposes as $\bigoplus_r V_{j_r}\otimes[N-1-r,r]$ under $SU(2)\times S_{N-1}$. Coupling the triplet to $V_{j_r}$ yields inequivalent sectors. The ranks of $P_+^{(r)},P_0^{(r)},P_-^{(r)}$ are $(N+2-2r)m_r$, $(N-2r)m_r$, and $(N-2-2r)m_r$, respectively. The first is always present, the second requires $j_r\ge1/2$, and the third requires $j_r\ge1$.

\begin{table}[!htbp]
\centering
\caption{Active coefficient index ranges ($0\le r\le\text{max}$) and fixed terminal coefficients $b_{k+1},c_k$ of $G_1$, with $k=\lfloor(N-3)/2\rfloor$ (Theorem~\ref{thm:seed-classification}).}
\label{tab:seed-terminal}
{\footnotesize\setlength{\tabcolsep}{3.5pt}\renewcommand{\arraystretch}{1.15}
\begin{tabular}{@{}lccccc@{}}
\toprule
$N$ & $a_r$ & $b_r$ & $c_r$ & $b_{k+1}$ & $c_k$\\
\midrule
$2k+3$ & $k+1$ & $k$ & $k$ & absent & $\dfrac{4}{3(N-1)}$\\[2.0ex]
$2k+4$ & $k+1$ & $k+1$ & $k$ & $\dfrac{4}{3N}$ & $\dfrac{2(2N-1)}{3N(N-2)}$\\
\bottomrule
\end{tabular}}
\end{table}

For the active indices in Table~\ref{tab:seed-terminal}, the coefficients entering the completeness equations are
\begin{equation}
\begin{aligned}
 \alpha_r&=\frac{(N-2r)(N-r+1)}{N-2r+1},\\
 \gamma_r&=\frac{(r+1)(N-2r)}{N-2r-1},\\
 \beta_r^-&=\frac{(N-r+1)(N-2r-1)}{2(N-2r+1)},\\
 \beta_r^+&=\frac{(r+1)(N+1-2r)}{2(N-2r-1)},
\end{aligned}
 \label{eq:orbit-coefficients}
\end{equation}

\subsection{Permutation averaging and spin coupling}

The $N$ ports decompose under $SU(2)\times S_N$ as~\cite{studzinski2017port,mozrzymas2018optimal,StudzinskiMozrzymasKopszak2022}
\begin{equation}
 (\mathbb C^2)^{\otimes N}
 \cong\bigoplus_{s=0}^{\lfloor N/2\rfloor}
 V_{L_s}\otimes[N-s,s],
 \qquad L_s=\frac N2-s,
 \label{eq:port-schur-decomposition}
\end{equation}
with $h_s=\dim[N-s,s]=\binom Ns-\binom N{s-1}$ ($\binom N{-1}=0$). Coupling $C$ (spin $1/2$) gives total spins $J=L_s\pm1/2$ (the minus branch only when $L_s\ge1/2$), with mutually orthogonal irreducible block projectors $E_s^+$ and $E_s^-$, each occurring once. For an $SU(2)\times S_{N-1}$-invariant operator $X$, the orbit sum $\mathcal S(X)=\sum_{i=1}^N V_{(1i)}XV_{(1i)}^\dagger=(N/N!)\sum_{\pi\in S_N}V_\pi XV_\pi^\dagger$ is scalar on each block $E=E_s^\pm$. For $X=P\in\{P_+^{(r)},P_0^{(r)},P_-^{(r)}\}$ this scalar is $N\Tr(EP)/\Tr E=Nm_r p/h_s$. Here $p$ is zero for incompatible spins and otherwise the squared overlap between the pair-triplet and port-spin coupling schemes at fixed $J$. For each of the $m_r$ copies of spectator spin $j=j_r$, adding the spin of $A_1$ gives each allowed port spin $L=j\pm1/2$ once. These spins correspond to $[N-r,r]$ and $[N-r-1,r+1]$, respectively, omitting the minus branch at $j=0$~\cite{varshalovich1988quantum}.

For $P_+^{(r)}$ ($J=j+1$) only $L=j+1/2$ is allowed, so $p=1$. For $P_-^{(r)}$ ($J=j-1$) only $L=j-1/2$ is allowed, again with $p=1$. On $P_0^{(r)}$ ($J=j\ge1/2$), let $\mathbf R$ be the spectator spin and $\mathbf s_1,\mathbf s_C$ the spins of $A_1,C$. Since $(\mathbf s_1+\mathbf s_C)^2=2$ and $J=j$, we have $\mathbf R\cdot(\mathbf s_1+\mathbf s_C)=[J(J+1)-j(j+1)-2]/2=-1$. Exchange symmetry of the triplet equates the compressions of $\mathbf R\cdot\mathbf s_1$ and $\mathbf R\cdot\mathbf s_C$, so $\langle(\mathbf R+\mathbf s_1)^2\rangle=j(j+1)+\tfrac34-1=j(j+1)-\tfrac14$. Matching this against the two port-spin eigenvalues $(j+\tfrac12)(j+\tfrac32)$ (block $E_r^-$) and $(j-\tfrac12)(j+\tfrac12)$ (block $E_{r+1}^+$) fixes the squared overlaps to $q_+=j/(2j+1)=p_-$ and $q_-=(j+1)/(2j+1)=p_+$. Hence, whenever the projectors exist,
\begin{equation}
\begin{gathered}
 \mathcal S(P_+^{(r)})=\alpha_r E_r^+,
 \qquad \mathcal S(P_-^{(r)})=\gamma_r E_{r+1}^-,\\
 \mathcal S(P_0^{(r)})=\beta_r^-E_r^-+\beta_r^+E_{r+1}^+,
\end{gathered}
 \label{eq:orbit-sums}
\end{equation}
with $\alpha_r=Nm_r/h_r$, $\gamma_r=Nm_r/h_{r+1}$, $\beta_r^-=(Nm_r/h_r)p_-$, and $\beta_r^+=(Nm_r/h_{r+1})p_+$, which simplify via the binomial formulas for $m_r,h_s$ to~\eqref{eq:orbit-coefficients}. Substituting these ratios gives $A_r\beta_r^+/B_r=p_+\sqrt{\alpha_{r+1}}$ and $C_r\beta_r^-/B_r=p_-\sqrt{\gamma_{r-1}}$, turning the stationarity condition $f_r'(b_r)=0$ in~\eqref{eq:separated-trace} into~\eqref{eq:harmonic-root-optimality}.

\subsection{Completeness equations and three-port average}

Equating the scalar of $\mathcal S(G_1)$ to $1$ on every active block $E_s^\pm$ yields, with $k=\lfloor(N-3)/2\rfloor$, the initial equations $\alpha_0a_0=1$, $\beta_0^-b_0=1$, $\alpha_1a_1+\beta_0^+b_0=1$, and for each $1\le r\le k$ the interior equations
\begin{equation}
 \alpha_{r+1}a_{r+1}+\beta_r^+b_r=1,
 \qquad
 \beta_r^-b_r+\gamma_{r-1}c_{r-1}=1.
 \label{eq:bulk-completeness}
\end{equation}
For odd $N=2k+3$, the single terminal block $E_{k+1}^-$ ($J=0$) gives $\gamma_kc_k=1$. For even $N=2k+4$, the two terminal blocks $E_{k+2}^+$ and $E_{k+1}^-$ ($J=\tfrac12$) give $\beta_{k+1}^+b_{k+1}=1$ and $\beta_{k+1}^-b_{k+1}+\gamma_kc_k=1$. Solving these $N+1$ equations yields the fixed coefficients in Theorem~\ref{thm:seed-classification} and Table~\ref{tab:seed-terminal}, together with~\eqref{eq:seed-bulk}. Nonnegativity of $a_{r+1},b_r,c_{r-1}$ is equivalent to~\eqref{eq:seed-intervals}, proving Theorem~\ref{thm:seed-classification}.

To verify~\eqref{eq:u-stat-br}, work on the $A_1C$ triplet and write $\mathbf L=\mathbf s_1+\mathbf s_C$. For spectator ports $j,k$, put $\mathbf R_{jk}=\mathbf s_j+\mathbf s_k$ and $X_{jk}=\mathbf L\cdot\mathbf R_{jk}$. The fiducial effect of the unique symmetric three-port POVM for exact exclusion (eigenvalues $1/3,1,2/3$ for $J=2,1,0$ when the spectators form a triplet, zero for a spectator singlet) is $H_1^{\{1,j,k\}}=\tfrac19(4\mathbf R_{jk}^2-3X_{jk}-2X_{jk}^2)$ on the $A_1C$ triplet. Setting $n=N-1$, $\mathbf R=\sum_{j=2}^N\mathbf s_j$, and $X=\mathbf L\cdot\mathbf R$, the spin-$1/2$ identity $(\mathbf L\cdot\mathbf s_j)^2=\tfrac12-\tfrac12\mathbf L\cdot\mathbf s_j$ on the triplet gives $\sum_{j<k}\mathbf R_{jk}^2=\tfrac34n(n-2)+\mathbf R^2$, $\sum_{j<k}X_{jk}=(n-1)X$, and $\sum_{j<k}X_{jk}^2=\tfrac12n(n-2)-\tfrac12(n-2)X+X^2$. Using $\binom N3=(N/3)\binom n2$ in~\eqref{eq:three-port-subsampling} yields
\[
 G_1^{\mathrm U}=\frac{2n(n-2)+4\mathbf R^2+(1-2n)X-2X^2}{3N\binom n2}
\]
on the $A_1C$ triplet. On $P_0^{(r)}$, $X=-1$ and $4\mathbf R^2=(2j_r+1)^2-1$, proving~\eqref{eq:u-stat-br}.

\section{Second-round fidelity for qubits}
\label{app:second-pbt}

We prove Theorem~\ref{thm:reuse-pbt}. Throughout this appendix $n=N-1$. We use the singlet frame for each input. The first selected port is $i$, and sums over $j$ run over the $n$ other ports. Write $\mathbf s_j$ for their spins, $\mathbf R=\sum_j\mathbf s_j$, $\mathbf c$ for the spin of the new input $C_2$, and
\[
 P_j=\tfrac14\I-\mathbf s_j\cdot\mathbf c,\qquad
 Z=\mathbf R^2-\tfrac{3n}{4}\I.
\]
We suppress identity factors. Use $\tau$ for the normalized trace and $\tau_c$ for the normalized partial trace over $C_2$. In particular
\begin{equation}
 \tau Z=0,\qquad \tau Z^2=3n(n-1)/8.
 \label{eq:spin-var}
\end{equation}
Indeed $Z=2\sum_{j<k}\mathbf s_j\cdot\mathbf s_k$ and only identical pairs contribute to its second moment.

\subsection{The measurement in the second round}

Put $W=-4\mathbf R\cdot\mathbf c/n$, so that $\sum_jP_j=n(\I+W)/4$. Let $A=(\I+W)^{-1/2}$ on the support and zero on the kernel, and let $\Pi_0$ project onto that kernel. We complete the PGM uniformly,
\begin{equation}
 M_j=\frac4n A P_j A+\frac{\Pi_0}n,\qquad
 B=\frac12\sum_j(M_jP_j+P_jM_j).
 \label{eq:pgm-B}
\end{equation}
Thus $F_e(n,2)=\tau B$. We will need the dependence of $B$ on the retained ports, as well as its trace.

\emph{Remainder estimates.}
We write $H=O_{\rm tr}(n^a)$ when $(\tau |H|^p)^{1/p}=O_p(n^a)$ for every fixed $1\le p<\infty$. H\"older's inequality gives the corresponding product estimates. Normalized partial traces are contractive in these norms. Compression to a singlet on two qubits costs at most a factor $4^{1/p}$ since the trace is normalized.

Each component of $\mathbf R$ is $O_{\rm tr}(\sqrt n)$. In the trace of a product of $2k$ single-site spin components any site occurring once gives zero, so at most $k$ distinct sites contribute. In particular $\mathbf R^2=O_{\rm tr}(n)$ and $W=O_{\rm tr}(n^{-1/2})$. The normalized dimension of the sectors of spin $r>n^{2/3}/4$ is at most
\[
 (16n^{-4/3})^k\tau[(\mathbf R^2)^k]=O_k(n^{-k/3})
\]
for every positive integer $k$. On these sectors any operator of polynomially bounded norm contributes less than any inverse power of $n$ in each fixed normalized Schatten norm.

The allowed eigenvalues of $\I+W$ at spin $r$ are $1-2r/n$ and $1+2(r+1)/n$. Thus $\|A\|_\infty=O(\sqrt n)$ and $\Pi_0$ is confined to the high-spin tail. On the other sectors $\|W\|_\infty=O(n^{-1/3})$. Taylor expansion of $A$ through degree $k$ in $W$ therefore has remainder $O_{\rm tr}(n^{-(k+1)/2})$, by the moment estimates above.

\emph{Singlet compression.}
Set $T_j=(\mathbf R-\mathbf s_j)^2$. Write $P_j W^k P_j=P_j m_k$ and $P_j A P_j=P_j V_j$, with $m_k,V_j$ acting only on the other $n-1$ ports. On their spin-$t$ sector let $z=2t+1$. Coupling the singlet to these ports fixes the total spin at $t$. The spin of $\mathbf R$ is $t\pm1/2$ with respective weights $(z\pm1)/(2z)$. Indeed, after tracing out $C_2$, port $j$ is maximally mixed, so the weights are the dimension ratios for coupling spin $t$ to spin $1/2$. With $\mathbf J=\mathbf R+\mathbf c$, the operator
\[
 W=2(\mathbf R^2+3/4-\mathbf J^2)/n
\]
has eigenvalues $(2\pm z)/n$ on the respective branches. The minus branch is absent for $t=0$. Consequently
\[
 m_k=\sum_{\pm}\frac{z\pm1}{2z}\left(\frac{2\pm z}{n}\right)^k.
\]
Using $z^2=4T_j+1$ gives
\begin{align*}
 m_1&=3/n,\qquad m_2=(9+4T_j)/n^2,\\
 m_3&=(27+28T_j)/n^3,\\
 m_4&=(81+136T_j+16T_j^2)/n^4.
\end{align*}

As $T_j-\mathbf R^2=O_{\rm tr}(\sqrt n)$, expansion through degree two gives, uniformly in $j$,
\[
 V_j=\I-\frac{3}{2n}+\frac{3\mathbf R^2}{2n^2}
       +O_{\rm tr}(n^{-3/2}).
\]
Since $\Pi_0P_j=0$, we have $B=(4/n)\sum_j\operatorname{Re}(A P_j V_j)$, where $\operatorname{Re} H=(H+H^\dagger)/2$. The displayed approximation to $V_j$ is independent of $j$ and commutes with $W$. Summing first therefore gives
\[
 B=\sqrt{\I+W}\left(\I-\frac{3}{2n}+\frac{3\mathbf R^2}{2n^2}\right)
     +O_{\rm tr}(n^{-3/2}).
\]
Expanding the square root and using $\tau_c W=0$, $\tau_c W^2=4\mathbf R^2/n^2$ yields
\begin{equation}
 \tau_c B=\left(1-\frac{3}{4n}\right)\I+\frac Z{n^2}
                     +O_{\rm tr}(n^{-3/2}).
 \label{eq:reuse-B-marginal}
\end{equation}

\emph{Fresh pairs.}
To compare $n$ and $n-2$ fresh pairs we need one more order in the fidelity. By cyclicity,
\[
 F_e(n,2)=4\tau(AP_jAP_j)=\tau(V_j^2).
\]
Expanding through degree four gives
\begin{align*}
 V_j&=\I-\tfrac12m_1+\tfrac38m_2-\tfrac5{16}m_3
           +\tfrac{35}{128}m_4+O_{\rm tr}(n^{-5/2})\\
 &=\I+U_1+U_2+O_{\rm tr}(n^{-5/2}),\\
 U_1&=-\frac{3}{2n}+\frac{3T_j}{2n^2},\\
 U_2&=\frac{27}{8n^2}-\frac{35T_j}{4n^3}+\frac{35T_j^2}{8n^4}.
\end{align*}
For $q=n-1$, Eq.~\eqref{eq:spin-var} on $q$ ports gives $\tau T_j=3q/4$ and $\tau T_j^2=9q^2/16+3q(q-1)/8$. Hence $2\tau U_1=-3/(4n)-9/(4n^2)$ and $\tau(U_1^2+2U_2)=45/(16n^2)+O(n^{-3})$. Thus
\begin{equation}
 F_e(n,2)=1-\frac3{4n}+\frac9{16n^2}+O(n^{-5/2}).
 \label{eq:reuse-fresh}
\end{equation}
Subtracting the expansion at $n-2$ proves the assertion for the untouched pairs.

\subsection{Two contributions to the global fidelity}

For a global L\"uders measurement let $\mathbf L$ denote the spin on the triplet of the first input and the selected Alice port. With $G_i$ restricted to this triplet set
\[
 X=\mathbf L\cdot\mathbf R,\qquad K=\sqrt{(3N/4)G_i},
 \qquad Y=K^2-\I.
\]
Here $\tau$ includes the normalized trace $\tau_L$ over the triplet when present. Since each first outcome has probability $1/N$ and the first singlet lies in $\ker G_i$, we have $\tau K^2=1$.

To compute $\theta_j$ of Eq.~\eqref{eq:second-pbt}, trace out the first reference and all Bob registers except $B_j$ before applying $\sqrt{G_i}$. This leaves the Bell pair at $j$ and $N$ maximally mixed qubits. Rotating the two inputs to the singlet frame gives
\[
 \theta_j=\frac{N}{2^N}\Tr_{A_i C_1}
       \big(\sqrt{G_i}\,P_j\sqrt{G_i}\big),
\]
where $G_i$ here acts on the full space. The first triplet occupies $3/4$ of the space of $A_i C_1$, so
\[
 F_2=\sum_j \tau(M_j K P_j K).
\]
By $2KP_jK=K^2P_j+P_jK^2-[K,[K,P_j]]$, cyclicity and permutation symmetry, for any fixed $j$ we obtain
\begin{align}
 F_2-F_e(n,2)
 &=\tau[(\tau_LY)(\tau_c B)]\nonumber\\
 &\quad+\frac n2\tau([K,M_j][K,P_j]).
 \label{eq:reuse-decomposition}
\end{align}
The first term depends only on the marginal on Alice's retained ports. The second records the effect of the square root on the correlations with the tested Bob port.

\subsection{Expansion of the first effect}

For both first measurements in Theorem~\ref{thm:reuse-pbt} we claim that
\begin{align}
 Y={}&-\frac{X+\I}{n}
 +\frac{w(2\mathbf R^2-X^2)+2(1-w)X^2}{n^2}
 \nonumber\\
 &+O_{\rm tr}(n^{-3/2}),
 \label{eq:reuse-first-effect}
\end{align}
with $w=1$ for $G^{\mathrm U}$ and $w=5/12$ for the maximizer of Theorem~\ref{thm:qubit-optimum}. For $G^{\mathrm U}$ this follows immediately from the formula at the end of Appendix~\ref{app:orbit-coefficients},
\[
 K^2=\frac{2n(n-2)+4\mathbf R^2+(1-2n)X-2X^2}
                {2n(n-1)},
\]
since $X=O_{\rm tr}(\sqrt n)$.

\emph{Parametrizing a block.}
Consider a free block in Theorem~\ref{thm:seed-classification} of total spin $J=j_r$ and put $s=2J+1=N-2r$ and $y=(3N/4)b_r-1$. By Eqs.~\eqref{eq:seed-bulk} and~\eqref{eq:orbit-coefficients}, the eigenvalues of $Y$ associated to $a_{r+1},b_r,c_{r-1}$, respectively, are
\[
 \ell_+-v_+y,\qquad y,\qquad \ell_- -v_-y,
\]
where
\begin{align*}
 \ell_+&=-\frac{s-1}{2(N+s)},&
 v_+&=\frac{(s+1)(N-s+2)}{2(s-2)(N+s)},\\
 \ell_-&=\frac{s+1}{2(N-s)},&
 v_-&=\frac{(s-1)(N+s+2)}{2(s+2)(N-s)}.
\end{align*}
The corresponding eigenvalues of $X$ are $(s-3)/2,-1,-(s+3)/2$.

Let $Y_0$ be the auxiliary choice $y=0$ on every free block. This is feasible since $1+\ell_\pm>0$. On these blocks
\[
 Y_0=-(X+\I)(N+2X+3)^{-1}.
\]
The low-spin endpoints in Table~\ref{tab:seed-terminal} satisfy the same formula. For odd $N$, $c_k$ gives $Y_0=1/(N-1)$ at $X=-2$. For even $N$, $b_{k+1},c_k$ give $0,3/[2(N-2)]$ at $X=-1,-5/2$, respectively. The fixed top blocks $a_0,b_0,a_1$ are in the negligible tail. Indeed the total spin differs from the spin of $\mathbf R$ by at most one. Thus $s=O_{\rm tr}(\sqrt n)$ and we may restrict the expansion to $s\le N^{2/3}$, since $0\le K^2\le3N/4$ for every POVM. Expanding the inverse gives
\[
 Y_0=-\frac{X+\I}{n}+\frac{2X^2}{n^2}
        +O_{\rm tr}(n^{-3/2}).
\]

\emph{The optimal root.}
Denote the weighted mean of the $+,-$ entries with weights $(s+1)/(2s),(s-1)/(2s)$ by brackets. Equation~\eqref{eq:harmonic-root-optimality} becomes
\[
 (1+y)^{-1/2}=\big\langle(1+\ell-vy)^{-1/2}\big\rangle .
\]
Uniformly on $3\le s\le N^{2/3}$, $\ell_\pm=O(s/N)$ and $v_\pm$ are bounded and positive. Direct substitution gives
\begin{align*}
 \langle\ell\rangle&=\frac{s^2-1}{2(N^2-s^2)},\\
 \langle\ell^2\rangle&=\frac{s^2-1}{4N^2}+O(s^3/N^3),\\
 1+\langle v\rangle&=\frac{3(s^2-1)}{2(s^2-4)}+O(s/N).
\end{align*}
At $y=0$ the left side minus the right side is $O(s^2/N^2)$. For large $N$ a fixed neighborhood of zero is feasible and the derivative there is at most $-\tfrac12(1+y)^{-3/2}$. The unique root therefore satisfies $y_\star=O(s^2/N^2)$. Taylor expansion at zero yields
\begin{align*}
 y_\star&=\frac{\langle\ell\rangle-\tfrac34\langle\ell^2\rangle}
                   {1+\langle v\rangle}+O(s^3/N^3)\\
 &=\frac{5(s^2-4)}{24N^2}+O(s^3/N^3).
\end{align*}
For $G^{\mathrm U}$, Eq.~\eqref{eq:u-stat-br} gives $y_{\rm U}=(s^2-4)/[2(N-1)(N-2)]$. All three eigenvalues are affine in $y$ with bounded slopes on the indicated sectors. The fixed endpoints agree. Hence
\[
 Y_\star=Y_0+\tfrac5{12}(Y_{\rm U}-Y_0)+O_{\rm tr}(n^{-3/2}),
\]
using $s^3/N^3=O_{\rm tr}(n^{-3/2})$. This proves~\eqref{eq:reuse-first-effect}.

\subsection{The global gain}

The two values of $w$ give the same leading marginal. In fact, $\tau_L X=0$ and $\tau_L X^2=2\mathbf R^2/3$ by the spin-one trace identities. Thus
\[
 \tau_LY=\frac{4Z}{3n^2}+O_{\rm tr}(n^{-3/2}).
\]
Since $\tau Y=0$ exactly, the scalar part of~\eqref{eq:reuse-B-marginal} drops out of the first term of~\eqref{eq:reuse-decomposition}. By Eq.~\eqref{eq:spin-var},
\begin{align*}
 \tau[(\tau_LY)(\tau_c B)]
 &=\frac{4\tau Z^2}{3n^4}+O(n^{-5/2})\\
 &=\frac{1}{2n^2}+O(n^{-5/2}).
\end{align*}

For the second term, $Y=O_{\rm tr}(n^{-1/2})$ and
\[
 K=\I+Y/2-Y^2/8+O_{\rm tr}(n^{-3/2}).
\]
Here the scalar remainder is bounded by a constant times $|y|^3$ for all $y\ge-1$. Put $D_j=[\mathbf L\cdot\mathbf s_j,P_j]$. Then $[X,P_j]=D_j$, while $[\mathbf R^2,P_j]$ and $[X^2,P_j]$ are $O_{\rm tr}(\sqrt n)$, since only the spin at $j$ fails to commute with $P_j$. Consequently
\begin{align*}
 [K,P_j]&=-D_j/(2n)+O_{\rm tr}(n^{-3/2}),\\
 [K,M_j]&=(4/n)[K,P_j]+O_{\rm tr}(n^{-5/2}).
\end{align*}
For the second identity use~\eqref{eq:pgm-B} and $[K,A]=O_{\rm tr}(n^{-3/2})$. Indeed, the leading commutator between $K-\I$ and $A-\I$ is proportional to $[X,\mathbf R\cdot\mathbf c]/n^2$. The spin commutation relations make this numerator linear in $\mathbf R$, and all remaining terms have the stated bound by H\"older's inequality.

Finally $P_j(\mathbf L\cdot\mathbf s_j)P_j=0$ and $\tau[(\mathbf L\cdot\mathbf s_j)^2P_j]=1/8$, giving $\tau(D_j^2)=-1/4$. Thus
\[
 \frac n2\tau([K,M_j][K,P_j])
 =-\frac{1}{8n^2}+O(n^{-5/2}).
\]
Adding the two contributions in~\eqref{eq:reuse-decomposition} proves the global gain.

\subsection{Using all pairs after measuring a triple}
\label{app:sampled-reuse}

Condition on the sampled triple and the first outcome. Call the two retained ports in the triple $a,b$ and let $Q$ be the triplet projector on $A_a A_b$. Triplet support and rotation invariance give the marginal $Q/3$ on $A_a A_b$. The other $n-2$ pairs are ideal and independent. Relabeling the ports leaves the second PGM covariant, so the fidelity obtained using all $n$ pairs is independent of the triple.

\emph{Individual Bell fidelity.}
Let $E_i=\Gamma^{-1}\Gamma_i$ be the first effect on the triple in the singlet frame of Theorem~\ref{thm:exact-threshold}. The Bell fidelity $f$ of either affected pair follows by contracting just this pair as in~\eqref{eq:pair-contraction}. Conditioning on the first label contributes a factor three, giving
\[
 f=\frac3{32}\Tr\!\left[(\Tr_{A_a}\sqrt{E_i})^2\right].
\]
On the product of two triplets write $U_J$ for the total-spin projectors. Section~\ref{sec:sample-global} gives $\sqrt{E_i}=U_2/\sqrt3+U_1+\sqrt{2/3}\,U_0$. After tracing out $A_a$, only spin $3/2$ can contribute to $\Tr_{A_a} U_2$ and only spin $1/2$ to $\Tr_{A_a} U_0$. By rotation invariance and the ranks these partial traces are $5/4$ and $1/2$ times the corresponding projectors. The sum over $J$ of the partial traces is $3\I/2$ on the first triplet tensored with $A_b$. Therefore $\Tr_{A_a}\sqrt{E_i}$ has eigenvalues $(1+5/\sqrt3)/4$ and $1+1/\sqrt6$ with multiplicities four and two on this support. This yields the value of $f$ in Theorem~\ref{thm:reuse-pbt}.

\emph{Affected and untouched ports.}
Write $D=4Q/3=\I+(4/3)\mathbf s_a\cdot\mathbf s_b$ for the density of the Alice marginal relative to normalized trace. For $j\ne a,b$ the summand of~\eqref{eq:second-pbt}, including the factor $1/4$, is $\tau(M_jP_jD)$. We first sum the real part of this expression over all $j$ and then correct the terms for $a,b$. The initial sum is $\tau(BD)$. Permutation symmetry of $B$ gives
\begin{align*}
 \tau[B(D-\I)]&=\frac{4\tau(BZ)}{3n(n-1)}
                =O(n^{-2}).
\end{align*}
Here $\tau(BZ)=O(1)$ by Eqs.~\eqref{eq:spin-var} and~\eqref{eq:reuse-B-marginal}. Thus the initial sum agrees with $F_e(n,2)$ up to $O(n^{-2})$.

For $j=a,b$ the actual summand is $2\tau(M_j\theta_{\rm loc})$, where $\theta_{\rm loc}$ is the normalized marginal on $A_a A_b C_2$ after relabeling $B_j$ and rotating to the singlet frame. The factor two is the local dimension $2^3$ divided by four in~\eqref{eq:second-pbt}. In particular $\Tr(P_j\theta_{\rm loc})=f$ on these three qubits. Expand
\[
 M_j=\frac4n\left(P_j-\frac{WP_j+P_jW}{2}\right)
       +O_{\rm tr}(n^{-2}).
\]
In both expressions for the summand, all other factors act only on these three qubits. Tracing out the untouched ports in the linear terms replaces $W$ by $-4(\mathbf s_a+\mathbf s_b)\cdot\mathbf c/n$. These terms therefore contribute $O(n^{-2})$. As $\tau(P_jD)=1/4$, the initial contribution is $1/n+O(n^{-2})$ and the actual one is $f/n+O(n^{-2})$. Replacing both terms proves
\[
 F_2^{\rm all}=F_e(n,2)-2(1-f)/n+O(n^{-2}).
\]
This completes the proof of Theorem~\ref{thm:reuse-pbt}.

\emph{Local states for the spin decomposition.}
For an affected port let $U$ project onto spin $3/2$ on the three local qubits. Triplet support and rotation invariance give
\[
 \theta_{\rm loc}=(1-p)\frac U4+p\frac{Q\otimes\I-U}{2},
 \qquad p=4f/3.
\]
Indeed, $P_j$ has expectation zero in the spin-$3/2$ sector and $3/4$ in the spin-$1/2$ sector of $Q\otimes\I$, by symmetry of $a,b$ and angular momentum addition. For an untouched tested port the local density is $QP_j/3$. In either case, coupling the remaining untouched ports to a collective spin gives the two contributions used in Table~\ref{tab:second-round}.

\subsection{The cost of forgetting the triple}
\label{app:forgotten}

For the sampled qubit measurement of Sec.~\ref{sec:sample-global}, the minimum second-round Bell overlap after forgetting the triple is of order $1/n$. More explicitly, for $n=N-1\ge3$ and $a_*=(1-4f/3)/4>0$, with $f$ as in Theorem~\ref{thm:reuse-pbt},
\begin{equation}
 \frac{2a_*(n-2)}{n(n-1)}\le \min_M f_{2|i}\le \frac6n,
 \label{eq:forgotten-rate}
\end{equation}
where Alice can choose any second POVM given $i$.

For the upper bound, use an exact measurement on three fixed remaining ports. Each belongs to the first triple with conditional probability $2/n$. If the triples are disjoint, all three pairs are ideal and the overlap vanishes. The union bound gives the claim.

For the lower bound, fix a tested port $j$. Conditional on $i$ and on $j$ belonging to the first triple, the other affected port $k$ is uniform over the $n-1$ choices. Write $Q_{jk}$ for the triplet projector on $A_jA_k$. The expression for $\theta_{\rm loc}$ in Appendix~\ref{app:sampled-reuse} gives $\theta_{\rm loc}\succeq a_* Q_{jk}\otimes\I_{C_2}$ since $p/2\ge a_*$. Each of the other $n-2$ ports contributes $\I/2$ on Alice's side. Keeping only the terms with $j$ in the first triple gives
\[
 \theta_j\succeq\frac{2a_*}{n\,2^{n-2}(n-1)}
 \sum_{k\ne j} Q_{jk}\otimes\I_{C_2},
\]
where $k$ ranges over the other retained ports and spectator identities are implicit. Writing $\mathbf S=\sum_{k\ne j}\mathbf s_k$, we have
\[
 \sum_{k\ne j}Q_{jk}
 =\frac{3(n-1)}4\I+\mathbf s_j\cdot\mathbf S
 \succeq\frac{n-2}2\I.
\]
Indeed, coupling spin $1/2$ to spin $s\le(n-1)/2$ gives $\mathbf s_j\cdot\mathbf S\ge-(s+1)/2$ in that sector. Substituting in Eq.~\eqref{eq:second-overlap} and using $\sum_j\Tr M_j=2^{n+1}$ proves the lower bound.

\bibliography{main26v14}
\end{document}